\PassOptionsToPackage{dvipsnames}{xcolor}
\documentclass[prl,twocolumn, aps,amssymb,longbibliography,showpacs,superscriptaddress,nofootinbib,floatfix]{revtex4-1}

\usepackage{graphicx}
\usepackage{float}
\usepackage{dcolumn}
\usepackage{siunitx}
\usepackage{mathtools}

\usepackage{physics}
\normalsize
\usepackage{booktabs,makecell,tabularx}
\usepackage{comment}
\usepackage{dsfont}
\usepackage[export]{adjustbox}
\usepackage{multirow}

\usepackage[dvipsnames]{xcolor}
\usepackage{hyperref}
\hypersetup{
  colorlinks   = true,
  urlcolor     = Blue,
  linkcolor    = BrickRed,
  citecolor   = PineGreen
}

\usepackage{bm}
\usepackage{array}
\newcommand{\beff}{\beta_{\rm eff}}
\newcommand{\beffE}{\beta_{\rm eff,E}}
\newcommand{\beffP}{\beta_{\rm eff,P}}

\begin{document}

\title{Quench spectroscopy in conformal systems beyond quasiparticles}

\author{Méabh~I.~L. Allen}

\affiliation{Department of Physics, University of California, Berkeley, California 94720 USA}

\author{Jack Kemp}
\affiliation{TCM Group, Cavendish Laboratory, University of Cambridge, JJ Thomson Avenue, Cambridge, CB3 0US UK}

\author{Joel~E. Moore}
\affiliation{Department of Physics, University of California, Berkeley, California 94720 USA}
\affiliation{Materials Science Division, Lawrence Berkeley National Laboratory, Berkeley, CA 94720, USA}

\author{Benjamin Béri}
\affiliation{TCM Group, Cavendish Laboratory, University of Cambridge, JJ Thomson Avenue, Cambridge, CB3 0US UK}
\affiliation{DAMTP, University of Cambridge, Wilberforce Road, Cambridge, CB3 0WA, UK}

\begin{abstract}
Extracting universal data from the dynamics of strongly correlated quantum critical systems is a key objective for quantum simulation. In (1+1)D conformally invariant systems, finite-temperature quenches can reveal scaling dimensions directly through relaxation rates. However, whether this approach extends to conformal systems without quasiparticles remains unclear. Here we address this question by developing quench protocols for conformal data extraction in single and coupled Sachdev–Ye–Kitaev models---strongly interacting and quantum-chaotic systems with emergent conformal symmetry in time. We demonstrate analytically and numerically that late-time relaxation rates encode the scaling dimensions of the infrared theory, including those of higher bosonic primaries and operators with continuously tunable dimensions. Ratios of relaxation rates yield universal data independent of temperature. 
Our results suggest that nonequilibrium relaxation offers a probe of conformal quantum criticality in a broad class of systems beyond the constrained (1+1)D setting.
\end{abstract}
\maketitle

 Quench dynamics offer a direct probe of universal physics in quantum many-body systems~\cite{Polkovnikov2011,
CalabreseEsslerFagotti2011,
KarraschMoore2014,
LiuSuh2014,Mitra_2018,
Titum2019} and are particularly well suited to quantum simulation experiments, where real-time evolution is directly accessible~\cite{Keesling2019,DupontMoore2022,WeiKemp2022,BehrendsBeri2022,ChenYao2025,Andersen2025,Fang2025}. 
Relaxation times of local observables following suitably prepared quenches were shown to be directly controlled by equilibrium critical data in ($1+1$)D conformal field theories (CFTs)~\cite{CalabreseCardy2006}. While the initial state assumed in this field-theoretic prediction is challenging to prepare, recent work showed that shallow quenches---small changes in Hamiltonian parameters at nonzero temperature---can recover the universal predictions in critical spin chains~\cite{WAK26}.

However, the emergent CFTs describing such spin chains possess highly constraining Virasoro symmetry, with excitations organized into left- and right-moving sectors. The relaxation-time predictions exploit this extended conformal symmetry, while the chiral structure provides a physical interpretation in terms of ballistic quasiparticle propagation and the associated spreading of correlations and entanglement~\cite{CalabreseCardy2006,WAK26,CalabreseCardy2005,Calabrese_Cardy_2016}. \emph{A priori}, it is unclear whether quench spectroscopy extends to conformal quantum matter beyond this special symmetry structure, a question of particular relevance to strongly correlated systems without quasiparticles~\cite{WitczakKrempaSorensenSachdev2014,Lee2018}.
  
\begin{figure}[t!]
\centering
\includegraphics[width=\columnwidth]{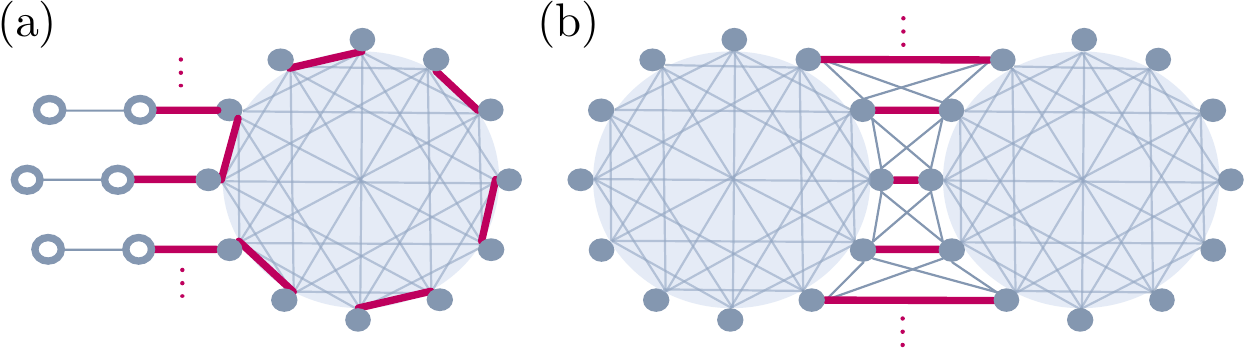}
\caption{Schematic of our shallow-quench protocols. Magenta bonds denote perturbations switched off at $t=0$, after which the system evolves under the SYK Hamiltonian;
the remaining bonds depict interactions retained during the evolution.
(a) In single SYK, a bilinear mass deformation pairs Majorana fermions (dots) to probe the fermion scaling dimension, while coupling each Majorana to auxiliary fermions (rings) excites the tower of bosonic primaries. (b) In KKTZ, two SYK systems interact through correlated random quartic couplings, including inter-flavor interactions of strength $\alpha$. Quenching the coupling to the inter-flavor bilinear $Q=(i/N)\sum_j\chi_1^j\chi_2^j$ probes its continuously tunable scaling dimension $h_Q(\alpha)$.}
\label{fig:schematic}
\end{figure}

We address this question using the Sachdev--Ye--Kitaev (SYK) model~\cite{Sachdev1993,Kitaev2015,Maldacena_Stanford_2016}, demonstrating that the spectroscopic principle survives in a strongly interacting, nearly conformal system without a quasiparticle description. SYK captures aspects of the strongly correlated behavior of strange metals and other non-Fermi liquids~\cite{Sachdev2015,Sachdev2010Holographic,DavisonSachdev2017,Rosenhaus_2019,Haldar2020,ChowdhurySachdev2022} and provides a valuable theoretical testing ground: its low-energy physics is described by a perturbed CFT in $(0+1)$D, without chiral structure, while also exhibiting strong quantum chaos~\cite{MaldacenaShenkerStanford2016,GarciaGarciaVerbaarschot2016,KobrinMooreStanfordYao2021}.

We design quench protocols that probe the rich SYK conformal  spectrum~\cite{Maldacena_Stanford_2016,PolchinskiRosenhaus2016,Cruz_Tarnopolsky_2023}; we extract scaling dimensions of fermions, members of a tower of bosonic composite operators, and, in coupled SYK, a composite operator with a continuously tunable  dimension.
Our approach complements previous studies of quenches, thermalization, and relaxation in SYK~\cite{Eberlein_Kasper_Sachdev_Steinberg_2017,Kourkoulou_Maldacena_2017,BhattacharyaJatkarSorokhaibam2019,NosakaNumasawa2020,LarzulSchiro2022} by systematically targeting distinct sectors of the conformal spectrum.

In single SYK, we combine mass-deformation and auxiliary-fermion quenches to extract a universal, temperature-independent ratio of fermionic and bosonic relaxation rates  [Fig.~\ref{fig:schematic}(a)]. In the Kim--Klebanov--Tarnopolsky--Zhao (KKTZ) model, comprising two coupled SYK systems~\cite{Kim_Klebanov_Tarnopolsky_Zhao_2019}, we show that quenching the coupling to an inter-flavor bilinear reveals its continuously tunable scaling dimension directly from the relaxation dynamics along a line of critical points [Fig.~\ref{fig:schematic}(b)].

\textit{Shallow quenches to conformal systems}---
Consider a $(0+1)$D Hamiltonian $H_c$ that has a low-energy conformal limit with time-reparameterization symmetry. This is realized emergently in SYK, with qualifications we discuss below~\cite{Maldacena_Stanford_2016}.  We prepare the perturbed thermal state
\begin{equation}
    \rho_{\beta,g} \sim e^{-\beta(H_c+gH')},
    \label{eq:rhoi}
\end{equation}
where $H'$ is a perturbing operator, $\beta$ the inverse temperature, and $g$ the dimensionless perturbation strength. At $t=0$, the perturbation is switched off and the system evolves under $H_c$.

We adapt the quench-spectroscopy framework developed for $(1+1)$D critical spin chains~\cite{WAK26} to this $(0+1)$D setting, using time reparameterizations to relate zero- and finite-temperature conformal correlators~\cite{Maldacena_Stanford_2016}.

Consider a perturbation $H'=J\Phi$~\cite{Hsum}, where $\Phi$ is a dimensionless primary field of scaling dimension $x_\Phi$ and $J$ is the characteristic microscopic energy scale of $H_c$. For shallow quenches (sufficiently small $g$) in the conformal regime ($\beta J\gg1$), linear response yields the late-time ($t\gg\beta/2\pi$) behavior of the induced one-point function (see App.~\ref{app:A})
\begin{equation}
\langle\Phi(t)\rangle
\simeq g\,a_\Phi(\beta J)^{1-2x_\Phi}
e^{-2\pi x_\Phi t/\beta}.
\label{eq:Phi(t)}
\end{equation}
For nonzero $a_\Phi$ (given in App.~\ref{app:A}), the scaling dimension $x_\Phi$ is encoded directly in the relaxation rate $\Gamma_\Phi=2\pi x_\Phi/\beta$. Ratios of relaxation rates at a common temperature thus equal ratios of scaling dimensions. Unlike for shallow thermal quenches in $(1+1)$D, the scaling form contains no prefactor linear in $t$, previously associated with the growth of correlations inside an expanding quasiparticle light cone~\cite{WAK26}.

In SYK, higher bosonic primaries involve temporal derivatives of fermion bilinears, making their one-point functions difficult to access directly. We therefore extend the quench-spectroscopy framework to nonequilibrium two-point functions of a primary $\Psi$ of scaling dimension $x_\Psi$ after a $H'=J\Phi$ quench. At late times ($t_\pm\gg \beta/2\pi$):
\begin{equation}
\delta\langle\Psi(t_+)\Psi(t_-)\rangle
\sim g
(\beta J)^{1-2x_{\Psi}-x_\Phi}
\mathcal A_{\Psi\Phi}\left(\delta t/\beta\right)
e^{-2\pi x_\Phi t/\beta},
\label{eq:Gcentral}
\end{equation}
where $t_\pm =t \pm \delta t/2 $ are defined in terms of central time, $t $, and relative time, $ \delta t$, $\mathcal A_{\Psi \Phi} $ is a dimensionless relative-time scaling function, and
$\delta\langle\Psi(t_+)\Psi(t_-)\rangle$ denotes the nonequilibrium correction relative to the equilibrium correlator at $\beta$ (see App.~\ref{app:A}).

The measured relaxation rates can depart from
$\Gamma_\Phi=2\pi x_\Phi/\beta$ in the conformal regime for two distinct
reasons: quench-induced changes in the effective
temperature, which rescale all decay rates, and
irrelevant deformations of the post-quench
Hamiltonian, which can produce mode-dependent
corrections to the effective scaling dimensions.
The former cancel in ratios of relaxation rates,
while the latter become particularly pronounced
near marginality, as we demonstrate in coupled SYK.

\begin{table}[t]
\setlength{\tabcolsep}{0.5em}
\begin{tabular}{llll}
\toprule
Model & Observable & IR sector $\Phi$ & $x_\Phi$ \\
\midrule
\multirow{4}{*}{SYK}
& $P$ & $\chi\chi$ & $2\Delta=1/2$ \\
& $\delta G$ & $O_{h_0}\sim \chi \partial_t \chi $ & $h_0=2$ \\
& $\delta G$ & $O_{h_1}\sim \chi \partial_t^3 \chi $ & $h_1\simeq3.77$ \\
& $\delta G$ & $O_{h_2}\sim \chi \partial_t^5 \chi $ & $h_2\simeq5.68$ \\
\midrule
KKTZ
& $Q$ & $\chi_1\chi_2 -\chi_2\chi_1$ & $h_Q(\alpha)$ \\
\bottomrule
\end{tabular}

\caption{\label{tab:scalingdimensions}
Conformal sectors probed by the quench protocols in the SYK and KKTZ models. The exceptional $h_0=2$ sector is associated with the stationary thermal background and the effective post-quench temperature. For the remaining sectors, the scaling dimensions $x_\Phi$ govern the relaxation
rates $\Gamma_\Phi=2\pi x_\Phi/\beta$. In SYK, the Majorana-pairing observable $P(t)$ probes the non-singlet bilinear sector of dimension $2\Delta$, while the central-time relaxation of $\delta G$    probes the singlet tower $O_{h_n}$, schematically represented by $\chi\partial_t^{2n+1}\chi$.
 In KKTZ, the inter-flavor bilinear $Q$ has a continuously tunable scaling dimension $h_Q(\alpha)$.
}

\end{table}
\textit{Quench probes of the SYK conformal spectrum}---As a concrete example of a conformal quantum many-body system without quasiparticles,
let us consider the SYK model~\cite{Sachdev1993,Maldacena_Stanford_2016}, a system of $N$ all-to-all interacting Majorana fermions,
\begin{equation}
    H_{\rm{SYK}}
    =
    -\frac{1}{4!}
    \sum_{i jkl=1}^{N}
    J_{ijkl}
    \chi_{i}\chi_{j}\chi_{k}\chi_{l},
\end{equation}
where the random couplings obey $\overline{J_{ijkl}}=0,\overline{J_{ijkl}^{2}}=3!J^2/N^3$. At large $N$ and strong coupling, $\beta J\gg1$, the
disorder-averaged theory develops an emergent
time-reparameterization symmetry~\cite{Maldacena_Stanford_2016,
Kitaev_Suh_2018,StanfordWitten2017}.
The conformal spectrum comprises the fermionic primary
$\chi$ of dimension $\Delta$ and a tower of bosonic
primaries $O_{h_n}(\tau)\sim
\chi_i(\tau)\partial_\tau^{2n+1}\chi_i(\tau)$ of
dimensions $h_n$~\cite{Maldacena_Stanford_2016,
PolchinskiRosenhaus2016,Gross_Rosenhaus_2017}
(see Table~\ref{tab:scalingdimensions}).
The low-energy action is described by the conformal
theory $S_c$ deformed by these irrelevant
bilinears~\cite{Tikhanovskaya_Guo_Sachdev_Tarnopolsky_2021,
Cruz_Tarnopolsky_2023},
\begin{equation}\label{eq:S_SYK}
    S_{\rm SYK}\sim S_c+
    J \sum_n u_n
    \int_0^\beta d\tau\,O_{h_n}(\tau).
\end{equation}
The equilibrium imaginary-time-ordered Green's function,
$G(\tau)=(1/N)\sum_j
\langle\mathcal T
\chi_j(\tau)\chi_j(0)\rangle_\beta$,
then admits a low-temperature expansion around the
conformal correlator, $G_c$:
\begin{equation}
    G(\tau)-G_c(\tau) = G_c(\tau)
\sum_n u_n(\beta J)^{1-h_n}
\mathcal F_n(\tau/\beta)+\cdots
,
    \label{eq:greensexpn}
\end{equation}
where $\mathcal F_n$ are dimensionless scaling functions. 

In order to cleanly extract scaling dimensions from the ratios of relaxation rates, we must design shallow quenches with overlap onto the different sectors of the conformal spectrum.
\begin{figure}[!t]
    \centering
    \includegraphics[width=\columnwidth]{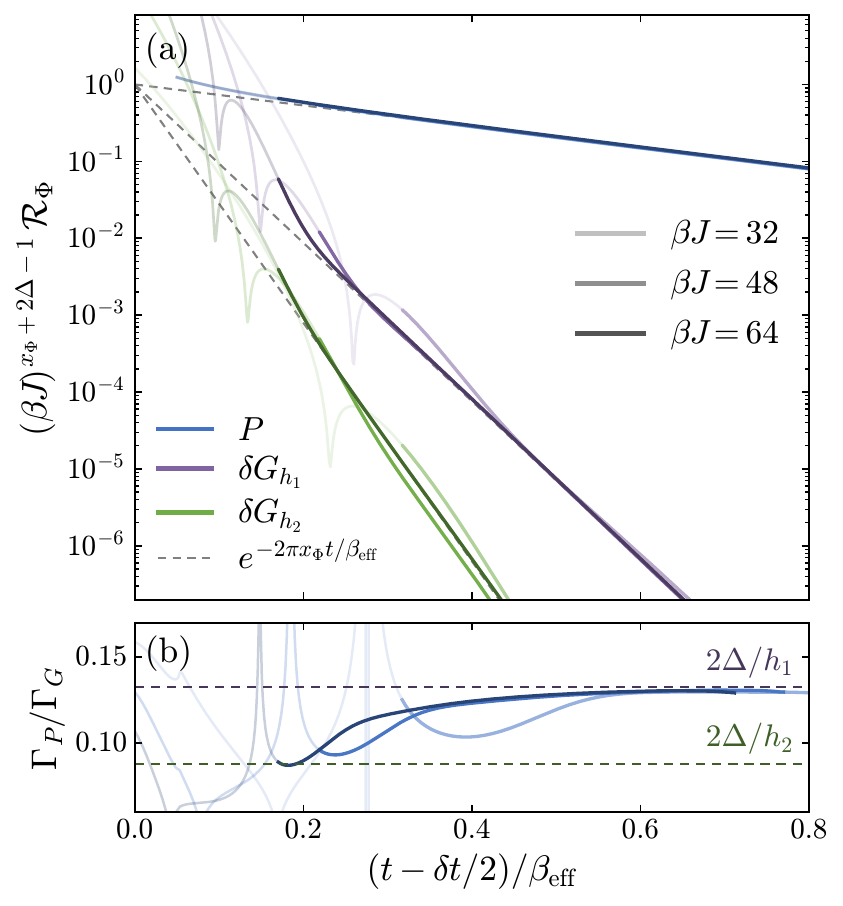} 
\caption{\label{fig:single_syk}
SYK conformal spectroscopy via quenching from a thermal state prepared with a mass deformation and fermionic bath [Eqs.~\eqref{eq:mass-H} and~\eqref{eq:dimer-H}]; results are shown for $v=0.02J$, $M=0.75J$, $\mu=6.25\times10^{-4} J$ and $N_{\rm d}\to\infty$.
(a) Relaxation of the responses
$\mathcal R_\Phi\in\{P,\delta G_{h_1},\delta G_{h_2}\}$,
rescaled according to the dimensions of the measured bilinear, $2\Delta $, and of the primary sourcing each response, $x_\Phi\in\{2\Delta,h_1,h_2\}$. Each channel is normalized by a single amplitude, common to all temperatures, such that the
predicted conformal decays (dashed) start at unity.
The $\delta G$ components are evaluated at fixed $\delta t=2\beta/(3\pi)$ and plotted against the earlier time of the pair, while $P$ has $\delta t = 0$.
Here, $\beta_{\rm eff}$ is calibrated from $P$, whose decay rate therefore agrees with the conformal prediction by construction. 
(b) Thermometer-free ratio of local decay rates $\Gamma_P/\Gamma_G$, plateauing within 3\% of $2\Delta/h_1$ at late times, with an intermediate-time feature near $2\Delta/h_2$. 
Numerical procedures are discussed in the Supplemental Material~\cite{SM}.}
\end{figure}
We first target the fermionic sector through a bilinear mass deformation. A natural preparation is provided by the mass-deformed SYK model~\cite{KMnote,NosakaNumasawa2020,Kourkoulou_Maldacena_2017},
\begin{equation}
H_{\rm m} = H_{\rm {SYK }} +i \mu \sum_{j=1}^{N/2} \chi_{2j-1}\chi_{2j}.
\label{eq:mass-H}
\end{equation}
The mass deformation pairs Majorana fermions, energetically
favoring a definite occupation of each pair. Switching off
the mass thus quenches a bilinear perturbation of infrared (IR)
scaling dimension $2\Delta$. We measure the
pairing observable
$P(t)=(4i/N)\sum_j
\langle\chi_{2j-1}(t)\chi_{2j}(t)\rangle$, an equal-time off-diagonal correlator whose late-time decay is governed by the fermion scaling dimension, $P(t)\sim \mu/J (\beta J)^{1-4\Delta}e^{-4\Delta\pi t/\beta}$, see ~Eq.~\eqref{eq:Phi(t)} and Ref.~\cite{NosakaNumasawa2020}. By contrast, the diagonal Green's function
$G$ retains its thermal form to linear order in $\mu$, and hence exhibits no
central-time relaxation at this order~\cite{NosakaNumasawa2020}.

A different quench strategy is required to target the bosonic primaries, because they appear as subleading corrections to $G$ [Eq.~(\ref{eq:greensexpn})]. The leading bosonic correction belongs to the exceptional $h_0=2$ sector associated with spontaneous breaking of time-reparameterization symmetry to  $SL(2,\mathbb{R})$. Weak explicit breaking by the UV kinetic term generates the Schwarzian action governing the resulting soft mode, which cannot be treated as an ordinary conformal primary~\cite{Maldacena_Stanford_Yang_2016,Kitaev_Suh_2018,StanfordWitten2017}.

To excite higher bosonic primaries beyond the 
$h_0=2$ sector, we seek a quadratic perturbation
with overlap onto the derivative bilinears of the
IR theory. This can be realized by coupling
the SYK Majoranas to auxiliary fermionic modes,
\begin{equation}
H_{\rm aux}=H_{\rm SYK}
+i\sum_{j=1}^{N}\sum_{k=1}^{N_{\rm d}}
\left(v_k\chi_j+\epsilon_k\xi_{j,k}\right)\eta_{j,k}.
\label{eq:dimer-H}
\end{equation}
where $N_{\rm d}$ is the number of auxiliary dimers
$(\eta_{j,k},\xi_{j,k})$ per SYK Majorana, with
energies $\epsilon_k$ and couplings $v_k$.
For $N_{\rm d}=1$, this reduces to a single-dimer
construction [Fig.~\ref{fig:schematic}(a)] with coupling $v=v_1$ and energy $M=\epsilon_1$, while
$N_{\rm d}\to\infty$ defines a quadratic fermionic
bath, which we parameterize by the same $v$ and $M$ (see~App.~\ref{app:B}). Integrating out the auxiliary modes generates
a frequency-dependent quadratic kernel to the initial-state SYK action. For a suitable bath spectral density, this kernel preserves the infrared critical behavior while effectively shifting the couplings $u_n$ to several bosonic primaries, generalizing the single-primary perturbation $H'=J\Phi$ considered above. The measured relaxation rate ratio is robust to variations in $N_{\rm d}$~\cite{SM}.
The bosonic sectors can be resolved through the central-time dependence of the fermionic Green's function [see~Eq.~\eqref{eq:Gcentral}].
\begin{figure*}[t]
  \centering
  \includegraphics[width=\textwidth]{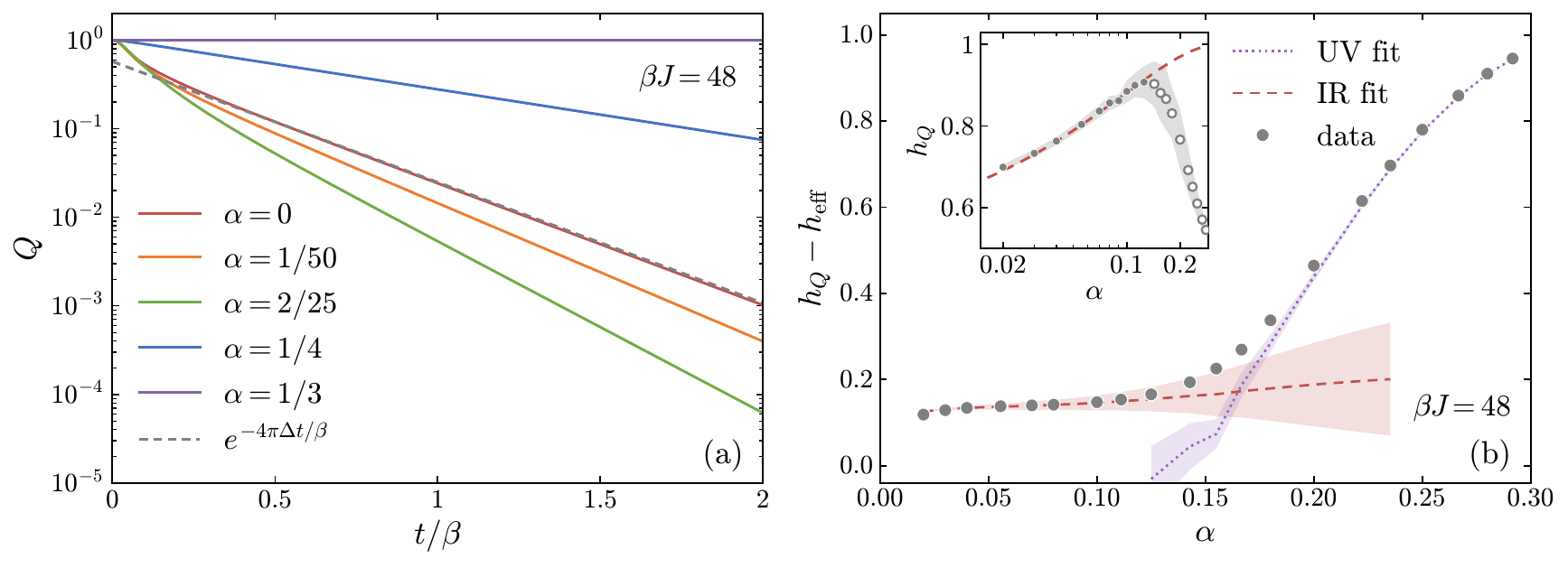}

\caption{\label{fig:fig3}
Quench spectroscopy of $h_Q(\alpha)$ in the KKTZ model.
(a) Normalized relaxation of $Q(t)$ for several $\alpha$ at $\beta J=48$. The dashed line shows the $\alpha=0$ conformal reference, $h_Q=2\Delta$. At $\alpha=1/3$, $Q$ becomes conserved due to a $U(1)$ symmetry.
(b) Difference between $h_Q(\alpha)$ and the effective scaling dimension $h_{\rm eff}=\beta \Gamma_Q/(2\pi)$ inferred from the relaxation rate $\Gamma_Q$, compared with IR (dashed) and UV (dotted) fits. The IR correction follows $h_Q-h_{\rm eff}=c_{\rm IR}(\beta J)^{1-2h_Q}$, while in the UV regime $\Gamma_Q\propto J(1/3-\alpha)^2$ near $\alpha=1/3$.
Both fits use $\beta J=6$--$42$ and are compared with $\beta J=48$ data.
Inset: $h_Q$ from two-parameter fits, compared with the analytical prediction (dashed). Filled and open circles distinguish the IR regime from the crossover toward UV-controlled relaxation. Shaded bands show fit uncertainties, including variation of the fitted $\beta J$ range~\cite{SM}.}
\end{figure*}

Crucially, the $h_0=2$ soft sector is associated with the
conserved energy~\cite{Maldacena_Stanford_2016}, which determines the post-quench equilibrium temperature. The corresponding stationary thermal contribution is
$C_{\rm th}(\delta t)\simeq
G_{\beta_{\rm eff}}(\delta t)-G_\beta(\delta t)$,
with $\beta_{\rm eff}$ the effective post-quench inverse temperature. The leading decay relative to this thermal background is governed by the first
conventional bosonic primary,
\begin{equation}
\begin{aligned}
&\delta G(t_+,t_-)\sim C_{\rm th}(\delta t) \\
&\!+ \sum_{n\geq1}g_n
\mathcal A_{\chi n}\left(\delta t/\beta\right)
(\beta J)^{1-2\Delta-h_n}e^{-2\pi h_n t/\beta}
+\cdots .
\end{aligned}
\label{eq:central-time-boson}
\end{equation}
We denote the $n$th term in the sum by $\delta G_{h_n}$,
with $g_n$ the preparation-dependent coupling to the
corresponding primary. Higher-order corrections from the soft-sector energy shift
are consistent with replacing $\beta$ by $\beta_{\rm eff}$
in the decay rates (see App.~\ref{app:B} and~\cite{SM}).

We combine the mass and auxiliary-fermion perturbations, Eqs.~\eqref{eq:mass-H}
and~\eqref{eq:dimer-H}, in a single quench for experimental simplicity. This allows all
relaxation channels to be probed at a common effective temperature.  Ratios of their asymptotic decay rates then yield universal ratios of conformal dimensions, providing a temperature-independent test of quench spectroscopy. We test this prediction by computing $P(t)$ and $G(t_+,t_-)$ numerically from the large-$N$ Schwinger--Dyson/Kadanoff--Baym equations~\cite{SM}.

 After a microscopic transient, the Green's functions undergo the expected scaling collapse in $\beta$ onto exponential decays [Fig.~\ref{fig:single_syk}(a)]. Their instantaneous decay rates develop a late-time plateau at the expected ratio  $2\Delta/h_1$ [Fig.~\ref{fig:single_syk}(b)]. The dynamics also reveal a faster-decaying contribution consistent with the subleading bosonic primary $O_{h_2}$: an intermediate-time feature appears near $2\Delta/h_2$ before the slower $h_1$ contribution starts to dominate. A two-exponential fit to $\delta G$ yields effective
dimensions $h_1\simeq3.83$ at all three temperatures in Fig.~\ref{fig:single_syk}
and a faster
exponent of approximately $5.64$.
Including conformal descendants brings $h_1$ within $0.9\%$ of its predicted value. To distinguish the contribution of
$O_{h_2}$ from those of the descendants of $O_{h_1}$,
we perform a more detailed conformal analysis and vary
the preparation kernel, finding evidence for an
independent $O_{h_2}$ contribution~\cite{SM}.

\textit{Tunable conformal dimensions in coupled SYK}---
Generalized and multi-flavor SYK models offer a richer
landscape of conformal data in $(0+1)$D~\cite{Gross_Rosenhaus_2017c,GrossRosenhaus2017Line}.
We consider the KKTZ model~\cite{Kim_Klebanov_Tarnopolsky_Zhao_2019},
whose two flavors of Majorana fermions share the same
random couplings $J_{ijkl}$,
\begin{equation}
\begin{aligned}
    H_{\mathrm{KKTZ}}
    =
    \frac{1}{4!}\sum_{ijkl}J_{ijkl}
    &\left(
        \chi_1^i\chi_1^j\chi_1^k\chi_1^l + 
        \chi_2^i\chi_2^j\chi_2^k\chi_2^l
        \right.
        \\
        &\quad\quad \left.+ 
        6\alpha\,\chi_1^i\chi_1^j\chi_2^k\chi_2^l
    \right).
\label{eq:kktz-hamiltonian}
\end{aligned}
\end{equation}
The inter-flavor coupling $\alpha$ parametrizes a line
of infrared fixed points along which the scaling dimension
$h_Q(\alpha)$ of the bilinear $Q=(i/N)\sum_j\chi_1^j\chi_2^j$
varies continuously~\cite{SM}.
 We consider $0<\alpha<1/3$~\cite{alpha_note}, where $h_Q(\alpha)$ is real and varies continuously from $1/2+\left(6\alpha/\pi\right)^{1/2}$ as $\alpha\to0^+$ to $1-27(1/3-\alpha)^2/[4(\pi+2)]$ as $\alpha\to1/3^-$~\cite{Kim_Klebanov_Tarnopolsky_Zhao_2019,SM}.

We source $Q$ in the initial thermal ensemble, 
\begin{equation}
    H = H_{\mathrm{KKTZ}} + i \mu \sum_j \chi_1^j\chi_2^j,
\end{equation}
and quench $\mu$ to zero at $t=0$. Related bilinear quenches have been studied in random-spin models whose large-$N$ equations map onto those of KKTZ~\cite{ZhouPanChenZhangZhai2021,spinnote}. At $\alpha=0$, the initial Hamiltonian is the
Maldacena--Qi model~\cite{Maldacena_Qi_2018}; quenching $\mu$ to zero then yields two decoupled
SYK systems. For $0<\alpha\leq1/3$, the quartic inter-flavor coupling remains present throughout the evolution. 

Figure~\ref{fig:fig3}(a) shows how the relaxation of $Q(t)$ changes as $\alpha$ increases from zero, where $h_Q(0)=2\Delta$. Eq.~\eqref{eq:Phi(t)} gives
$\langle Q(t)\rangle\sim
(\mu/J)(\beta J)^{1-2h_Q(\alpha)}
e^{-2\pi h_Q(\alpha)t/\beta}$,
so that the relaxation rate $\Gamma_Q$ directly tracks the continuously varying scaling dimension $h_Q(\alpha)$ in the conformal limit.
At finite $\beta J$, however, the effective scaling dimension $h_{\rm eff}=\beta \Gamma_Q/(2\pi)$ deviates systematically from $h_Q(\alpha)$ [Fig.~\ref{fig:fig3}(b)]. 
We identify two sources of these deviations: IR corrections to the
conformal relaxation rate and a crossover to UV-controlled relaxation near $\alpha=1/3$.

The leading IR correction arises from the double-trace
deformation $Q^2$ of scaling dimension $2h_Q$, which is
irrelevant for $0<\alpha<1/3$ but nearly marginal as
$\alpha\to0^+$. This yields (see App.~\ref{app:C})
$h_{\rm eff}(\beta J,\alpha)
=h_Q(\alpha)-c_{\rm IR}(\alpha)
(\beta J)^{1-2h_Q(\alpha)}+\cdots$.
For each $\alpha$ and $\beta J$, we extract $h_{\rm eff}$
from the late-time logarithmic slope of $|Q(t)|$.
At fixed $\alpha$, we then fit its temperature dependence
to the above form with $h_Q$ and $c_{\rm IR}$ as free
parameters, recovering the predicted conformal dimensions
to within $1.3\%$ for $1/50\leq\alpha\leq1/8$
[Fig.~\ref{fig:fig3}(b), inset].

Toward $\alpha=1/3$, a different mechanism takes over. At $\alpha=1/3$, the model acquires a $U(1)$ flavor
symmetry and $Q$ becomes the corresponding conserved
charge~\cite{Kim_Klebanov_Tarnopolsky_Zhao_2019}.
As $\alpha$ approaches this point at fixed temperature,
relaxation crosses over from the IR behavior described
above to a UV-controlled regime.
Since the symmetry-breaking perturbation is linear in
$1/3-\alpha$, Fermi's golden rule suggests a relaxation
rate $\Gamma_Q\propto J(1/3-\alpha)^2$~\cite{SM}.
The IR and UV predictions agree with the numerical results
on either side of the crossover [Fig.~\ref{fig:fig3}(b)].
Matching the UV rate to the conformal rate $2\pi h_Q/\beta$
gives a diverging inverse crossover temperature
$\beta_*J\sim(1/3-\alpha)^{-2}$, explaining the breakdown
of the IR extraction of $h_Q$ near $\alpha=1/3$.

\textit{Outlook}---
We have shown how quench dynamics can probe the conformal spectrum of SYK models. Combining the mass-deformation and auxiliary-fermion quenches yields a universal, temperature-independent ratio of relaxation rates in the conformal limit. In the KKTZ model, we extract a continuously tunable scaling dimension along a line of IR fixed points by accounting for finite-coupling corrections.

More broadly, our results demonstrate that quench spectroscopy requires neither quasiparticles nor integrability. Despite strong scrambling in SYK, the relaxation of suitably chosen observables remains organized by equilibrium conformal data. A natural next step is to investigate what conformal data
quench spectroscopy can reveal in higher spatial dimensions,
where conformal symmetry alone does not fix finite-temperature
two-point functions~\cite{KatzSachdev2014,PetkouStergiou2018}.

\begin{acknowledgments}
\textit{Acknowledgements} We thank F.~Essler, P.~Fendley, A.~Jean, J.~Kim, L.~Sá, J.~Wei, Z.~Wei, and N.~Yao for fruitful discussion. This research was supported by the Challenge Institute for Quantum Computation QLCI NSF Award 2553595 (MILA and JEM), Google.org through the Google PhD Fellowship (MILA), and EPSRC grant EP/V062654/1 (JK and BB). We acknowledge the use of AI in assisting with manuscript preparation, literature review, numerical implementation, and analytical derivations.

\end{acknowledgments}


\onecolumngrid
\section*{End Matter}
\twocolumngrid

\newcounter{endmatterappendix}
\renewcommand{\theendmatterappendix}{\Alph{endmatterappendix}}
\renewcommand{\theequation}{A\arabic{equation}}
\setcounter{equation}{0}

\renewcommand{\theequation}{A\arabic{equation}}
\renewcommand{\theHequation}{A.\arabic{equation}}
\setcounter{equation}{0}

\par\medskip

\refstepcounter{endmatterappendix}
\noindent\emph{ Appendix A: Scaling laws in shallow critical quenches}---
\label{app:A}
For a shallow quench from $H=H_c+gJ\Phi$, with
$|g|\ll(\beta J)^{x_\Phi-1}$, linear response gives
\begin{equation}
\langle\Phi(t)\rangle
=-g J\int_0^\beta d\tau\,
\langle\Phi(-i\tau)\Phi(t)\rangle_{c},
\end{equation}
where the subscript $c$ denotes conformal quantities. For a primary of dimension $x_\Phi$, the finite-temperature
conformal correlator takes the form
\begin{equation}
\langle\Phi(-i\tau)\Phi(t)\rangle_{c}
=C_\Phi\left[\frac{\beta J}{\pi}
\sin\frac{\pi(\tau+it)}{\beta}
\right]^{-2x_\Phi},
\end{equation}
where $C_\Phi$ depends on the operator normalization.
At $t\gg\beta/(2\pi)$, the imaginary-time integral yields Eq.~\eqref{eq:Phi(t)} with 
amplitude
\begin{equation}
a_\Phi=-C_\Phi 2^{2x_\Phi}\pi^{2x_\Phi-1}
\frac{\sin(\pi x_\Phi)}{x_\Phi}
\end{equation}
and corrections of order $\mathcal{O}\left(e^{-2\pi (x_\Phi +1) t/\beta}\right)$. Note that $a_\Phi$ vanishes for integer $x_\Phi$.

For the mass-deformed SYK quench, we define
$P=(4i/N)\sum_{j=1}^{N/2}\chi_{2j-1}\chi_{2j}$,
so that $H=H_{\rm SYK}+\mu NP/4$.
The pairing bilinear has IR dimension $2\Delta$.
At leading order in large $N$, its equilibrium
susceptibility factorizes into two fermion propagators,
\begin{equation}
\begin{aligned}
P(t)
&=-\frac{\mu N}{4}\int_0^\beta d\tau\,
\langle P(-i\tau)P(t)\rangle_{c}\\
&\simeq-2\mu \int_0^\beta d\tau\,\langle \chi(-i\tau)\chi(t)\rangle_c ^2.
\end{aligned}
\end{equation}
Here
$C_{\Delta} = b^\Delta,\, b=(1-2\Delta)\tan(\pi\Delta)/(2\pi)$.
At late times, $P(t)\simeq -\mu/J a_P(\beta J)^{1-4\Delta}e^{-4\pi\Delta t/\beta}$, with $a_P = 2 b^{2\Delta}2^{4\Delta}\pi^{4\Delta-1}
\sin(2\pi\Delta)/(2\Delta)$\cite{P_t}. Thus the decay rate follows Eq.~\eqref{eq:Phi(t)}
for a bilinear $x_\Phi=2\Delta$.
In contrast, the diagonal fermion Green's function has no linear response to the mass perturbation:
\begin{equation}
\begin{aligned}
    \delta G_{kk}^{(1)}(t_+,t_-)
    &\sim i \mu \sum_j \int_0^\beta d\tau\\
    &\times\big\langle
    [\mathcal T\chi_{2j-1}(-i\tau)\chi_{2j}(-i\tau)]\chi_k(t_+)\chi_k(t_-)\big\rangle_c.
\end{aligned}
\end{equation}
This vanishes by the disorder-averaged sign-flip symmetry, since at least one fermion
flavor appears an odd number of times, even when $k=2j-1$ or $k=2j$.

The finite-temperature three-point function of primaries $\Psi$ and $\Phi$ is
\begin{equation}
\begin{aligned}
&\langle\Phi(-i\tau)\Psi(t_+)\Psi(t_-)\rangle_{c}
=c_{\Psi\Psi\Phi}\left(\frac{\beta J}{\pi}\right)^{-x_\Phi-2x_\Psi}\\
&\quad\times
\left[
i\sinh\frac{\pi\delta t}{\beta}
\right]^{x_\Phi-2x_\Psi}
\prod_{a=\pm}
\left[
\sin\frac{\pi(\tau+it_a)}{\beta}
\right]^{-x_\Phi},
\end{aligned}
\end{equation}
where $c_{\Psi\Psi\Phi}$ is the three-point coefficient.
To linear order in the source of $\Phi$, the correction
to $G(t_1,t_2)=\langle\Psi(t_1)\Psi(t_2)\rangle$
is
\begin{equation}
\delta G_\Phi(t_1,t_2)
=-g J\int_0^\beta d\tau\,
\langle\Phi(-i\tau)\Psi(t_1)\Psi(t_2)
\rangle_{c}.
\end{equation}
Let $t=(t_1+t_2)/2$ and $\delta t=t_1-t_2$. For $t\pm\delta t/2\gg\beta/(2\pi)$, the three-point response takes the factorized form
\begin{equation}
\delta G_\Phi(t_1,t_2)
\sim \frac{c_{\Psi\Psi\Phi}}{C_\Psi C_\Phi}
G_{c}(\delta t;\beta)
\left[\frac{\beta J}{\pi}
\sinh\frac{\pi\delta t}{\beta}\right]^{x_\Phi}
\langle\Phi(t)\rangle,
\end{equation}
where $C_\Psi$ and $C_\Phi$ are the corresponding
two-point normalizations.
Using Eq.~\eqref{eq:Phi(t)}, we recover Eq.~\eqref{eq:Gcentral}, with $\mathcal A_{\Psi\Phi}(u)
=c_{\Psi\Psi\Phi}a_\Phi
[i\sinh(\pi u)/\pi]^{x_\Phi-2x_\Psi}/C_\Phi$.

\renewcommand{\theequation}{B\arabic{equation}}
\renewcommand{\theHequation}{B.\arabic{equation}}
\setcounter{equation}{0}
\par\medskip
\refstepcounter{endmatterappendix}
\noindent\emph{ Appendix B: Accessing higher bosonic primaries}---
\label{app:B}

The bosonic singlet spectrum of SYK contains the exceptional $h_0=2$ sector and a tower of higher primaries with irrational dimensions $h_1,h_2,\ldots$ Power-counting arguments indicate that the soft sector dominates the leading corrections to the Green's function.
Following a quench, however, the stationary shift between the initial and final thermal correlators can be separated from the decaying central-time response, allowing access to these higher-dimensional channels.

The equilibrium Schwinger--Dyson equations for a single SYK model are
\begin{equation}
\Sigma(\tau)=J^2G(\tau)^3,\qquad
G(i\omega_n)^{-1}=-i\omega_n-\Sigma(i\omega_n).
\end{equation}
The auxiliary modes in Eq.~\eqref{eq:dimer-H} modify the
inverse propagator by a quadratic kernel $K$. Integrating
out $N_{\rm d}$ independent auxiliary fermionic levels per
SYK Majorana gives the retarded kernel
\begin{equation}
K_{N_{\rm d}}^R(\omega)=
\sum_{k=1}^{N_{\rm d}}
\frac{v_k^2\omega}{\epsilon_k^2-(\omega+i0^+)^2}.
\label{eq:app-dimer-kernel}
\end{equation}
The auxiliary modes generate a frequency-dependent
quadratic perturbation with generic overlap onto the
bosonic bilinear tower of the IR theory.
Even a single dimer can therefore excite higher
primaries; changing the auxiliary spectrum modifies
their relative excitation amplitudes, while the
decay exponents are set by the post-quench SYK theory.

A single dimer has spectral density
$\rho_{\rm f}(\epsilon)=v^2\delta(\epsilon-M)$.
To ensure a consistent comparison, we choose the
continuum bath to reproduce the leading IR and UV behavior of the single-dimer
preparation. This
requires the spectral density
$\rho_{\rm f}(\epsilon)
=(2/\pi)\operatorname{Im}K_\infty^R(\epsilon)$
to satisfy
\begin{equation}
\int_0^\infty d\epsilon\,\rho_{\rm f}(\epsilon)=v^2,
\qquad
\int_0^\infty d\epsilon\,
\frac{\rho_{\rm f}(\epsilon)}{\epsilon^2}
=\frac{v^2}{M^2}.
\end{equation}
Imposing these conditions together with causality
and nonnegative spectral weight, a suitable
retarded kernel is
\begin{equation}
K_\infty^R(\omega)=
v^2\frac{\omega(M^2-\omega^2)}{(M-i\omega)^4}.
\label{eq:continuum-kernel}
\end{equation}
The corresponding spectral density vanishes quadratically at low energies, ensuring the induced perturbation is irrelevant at the SYK IR
fixed point. The regulated implementation of the kernels and other parameters used numerically are given in
Ref.~\cite{SM}.

Since the quench excites multiple IR channels, the shallow-quench expansion also contains mixed higher-order responses,
\begin{equation}
\begin{aligned}
    \delta G_{nm}(t_1,t_2)
    &\sim g_ng_mJ^2\int_0^\beta d\tau\,d\tau'\\
    &\quad\times\big\langle
    [\mathcal T O_{h_n}(-i\tau)O_{h_m}(-i\tau')]
    \chi(t_1)\chi(t_2)\big\rangle_{c} .
\end{aligned}
\end{equation}
Crucially, the component of the $h_0=2$ soft sector associated
with the conserved energy generates a correction
proportional to $t e^{-2\pi h_n t/\beta}$.
These secular terms are consistent with expanding the
decay about a shifted thermal scale,
\begin{equation}
e^{-2\pi h_n t/\beta}
\left[1-\frac{2\pi h_n t}{\beta}
\frac{\delta\beta}{\beta}+\cdots\right]
\simeq e^{-2\pi h_n t/\beta_{\rm eff}},
\end{equation}
where $\delta\beta=\beta-\beta_{\rm eff}$.
We incorporate this correction due to $h_0$ in the response of the $h_n$ sector by expressing decay rates in units of $\beta_{\rm eff}$~\cite{SM}.

As shown in Appendix~\ref{app:A}, each bosonic primary
contributes a leading decay $e^{-2\pi h_n t/\beta_{\rm eff}}$
to the diagonal Green's function.
The full finite-temperature three-point response also
contains subleading terms $e^{-2\pi(h_n+\ell)t/\beta_{\rm eff}}$,
with $\ell\in\mathbb{N}$, which share the same overall
amplitude scaling $(\beta J)^{1-h_n}$ relative to $G_c$.
These are distinct from contributions of independent higher
primaries, and incorporating them improves the accuracy
of the extraction, as detailed in Ref.~\cite{SM}.

We analyze the diagonal Green's-function correction
at fixed relative time $\delta t$, so that its time
dependence isolates relaxation in the central time.
For each $\beta J$, after removing a small linear drift,
a late-time fit to a single exponential plus a constant
determines the leading decay rate. Holding the leading
rate fixed, we refit the constant together with two
exponentials over an extended time interval to extract
the subleading component. The leading decay identifies $O_{h_1}$, while resolving
$O_{h_2}$ requires accounting for descendants~\cite{SM}. The local decay rate is evaluated
from the logarithmic derivative of $\delta G$ after
subtracting the stationary background.

\renewcommand{\theequation}{C\arabic{equation}}
\renewcommand{\theHequation}{C.\arabic{equation}}
\setcounter{equation}{0}
\par\medskip
\refstepcounter{endmatterappendix}
\noindent\emph{ Appendix C: Infrared corrections and extraction of $h_Q$.}---
\label{app:C}
For $0<\alpha<1/3$, the KKTZ inter-flavor bilinear $Q$
has IR dimension $h_Q(\alpha)$~\cite{Kim_Klebanov_Tarnopolsky_Zhao_2019}.
The leading correction to the conformal theory near
$\alpha\to0^+$ is the double-trace deformation $Q^2$.
With the microscopic normalization of $Q$ used above,
we write the post-quench action as
\begin{equation}
S=S_{c,\alpha}
-\frac{NJ\lambda_{Q^2}}{2}
\int_0^\beta d\tau\,Q^2(\tau)+\cdots,
\label{eq:appC-deformation}
\end{equation}
where $\omega_\alpha=2h_Q-1>0$ and $\lambda_{Q^2}$ is dimensionless. The quartic interactions, and hence this irrelevant deformation,
remain present after the bilinear quench.
At leading order in large $N$, double-trace insertions
resum the conformal retarded susceptibility
$G^R_{Q,c}$, defined with the normalization
$G^R_Q(t)=-iN\theta(t)\langle[Q(t),Q(0)]\rangle$,
into
\begin{equation}
G^R_Q(\Omega)=
\frac{G^R_{Q,c}(\Omega)}
{1+\lambda_{Q^2}J G^R_{Q,c}(\Omega)}.
\label{eq:appC-resum}
\end{equation}
The finite-temperature conformal two-point function $N\langle Q(\tau)Q(0)\rangle_c
=C_Q\left[
\beta J\sin(\pi\tau/\beta)/\pi\right]^{-2h_Q}$
gives, up to contact terms,
\begin{equation}
\begin{aligned}
G^R_{Q,c}(\Omega)
={}&-\frac{2C_Q}{J}\sin(\pi h_Q)
\left(\frac{2\pi}{\beta J}\right)^{\omega_\alpha}\\
&\times B\left(h_Q-\frac{i\beta\Omega}{2\pi},
1-2h_Q\right).
\end{aligned}
\label{eq:appC-conformal}
\end{equation}
Near the lowest conformal pole,
$\Omega_0=-2\pi i h_Q/\beta$,
the beta function has a simple pole,
$B(h_Q-h_{\rm eff},1-2h_Q)
\simeq(h_Q-h_{\rm eff})^{-1}$.
The shifted pole $\Omega_*=-2\pi i h_{\rm eff}/\beta$
therefore obeys
\begin{equation}
\begin{aligned}
h_{\rm eff}={}&h_Q-c_{\rm IR}(\beta J)^{1-2h_Q}
+\cdots,\\
c_{\rm IR}={}&2\lambda_{Q^2}C_Q\sin(\pi h_Q)
(2\pi)^{2h_Q-1}.
\end{aligned}
\label{eq:appC-heff}
\end{equation}
Thus the correction exponent is universal, while the amplitude
encodes the normalization-dependent coupling to $Q^2$.
The product $\lambda_{Q^2}C_Q$, and hence $c_{\rm IR}$,
is unchanged by rescaling $Q$.

We extract the conformal dimension without fixing it to
the ladder-kernel prediction by fitting the measured
$h_{\rm eff}=\beta\Gamma_Q/(2\pi)$ at fixed $\alpha$ to $h_{\rm eff}(\beta J)=h_{\rm fit}-c_{\rm fit}
(\beta J)^{1-2h_{\rm fit}}$.
Only $h_{\rm fit}$ and $c_{\rm fit}$ vary: the correction
exponent is fixed self-consistently by $h_{\rm fit}$.
Using $\beta J=12$--$48$, with the upper bound varied
up to $\beta J=60$ when estimating the uncertainty,
the extracted dimensions agree with
the IR prediction [Fig.~\ref{fig:fig3}(b), inset].
For the main panel, we instead fix $h_Q$ analytically and
fit $c_{\rm IR}$ over $\beta J=6$--$42$, testing the result
at $\beta J=48$.
The measured $h_{\rm eff}$ is obtained from the local decay rate
averaged over $t/\beta\in[1.5,1.9]$.  Uncertainties combine
fit covariance with variations of the $\beta J$ window; the two-parameter extraction becomes unreliable near
$\alpha=1/3$, where relaxation crosses over to the UV-controlled, nearly conserved-charge regime. Convergence is further discussed in~\cite{SM}.

\clearpage
\onecolumngrid
\clearpage
\hypersetup{pageanchor=false}
\setcounter{page}{1}
\setcounter{section}{0}
\setcounter{subsection}{0}
\setcounter{subsubsection}{0}
\setcounter{equation}{0}
\setcounter{figure}{0}
\setcounter{table}{0}
\renewcommand{\theequation}{S\arabic{equation}}
\renewcommand{\thefigure}{S\arabic{figure}}
\renewcommand{\thetable}{\Roman{table}}
\def\theHequation{Supplement.\arabic{equation}}
\def\theHfigure{Supplement.\arabic{figure}}
\def\theHtable{Supplement.\arabic{table}}
\def\theHsection{Supplement.\arabic{section}}
\def\theHsubsection{\theHsection.\arabic{subsection}}
\def\theHsubsubsection{\theHsubsection.\arabic{subsubsection}}
\renewcommand{\bibnumfmt}[1]{[S#1]}
\renewcommand{\citenumfont}[1]{S#1}

\begin{center}
\textbf{\large Supplementary Information: \\ Quench spectroscopy in conformal systems beyond quasiparticles}

\vspace{10pt}
\thispagestyle{plain}
Méabh~I.~L. Allen,\textsuperscript{1} Jack Kemp,\textsuperscript{2} Joel~E. Moore,\textsuperscript{1,3} and Benjamin Béri\textsuperscript{2,4}

\textsuperscript{1}\textit{\small Department of Physics, University of California, Berkeley, California 94720 USA} \\
\textsuperscript{2}\textit{\small TCM Group, Cavendish Laboratory, University of Cambridge, JJ Thomson Avenue, Cambridge, CB3 0US UK} \\
\textsuperscript{3}\textit{\small Materials Science Division, Lawrence Berkeley National Laboratory, Berkeley, CA 94720, USA} \\
\textsuperscript{4}\textit{\small DAMTP, University of Cambridge, Wilberforce Road, Cambridge, CB3 0WA, UK}
\end{center}

\section{Scaling forms and conformal predictions}\label{sec:theory}

\subsection{Boundary-state quenches and finite-temperature quenches in spin chains}\label{sec:bcft}

To place the SYK results in context, we first recall the boundary-state quench of Calabrese and Cardy~\cite{S_CalabreseCardy2005,S_Calabrese_Cardy_2016}. In a $(1+1)$D CFT, the initial state is 
\begin{equation}
    |\psi_0\rangle\propto e^{-\beta H_{\rm CFT}/4}|\psi_0^*\rangle,
\end{equation} 
where $|\psi_0^*\rangle$ is a conformally invariant boundary state, and $\beta/4$ is the extrapolation length characterizing its Euclidean evolution. Under subsequent real-time evolution with the conformal Hamiltonian, $U(t) =  e^{-i t H_{\rm CFT}}$, the one-point functions of primary fields with scaling dimension $x_\Phi$ decay at late times ($t\gg \beta/2\pi$) as
\begin{equation}
    \langle\Phi(t)\rangle \simeq A_b^{\Phi}\beta^{-x_\Phi}e^{-2\pi x_\Phi t/\beta},
\end{equation} 
 where $A_b^{\Phi}$ depends on the
boundary condition. Consequently, ratios of relaxation rates are fixed by ratios of scaling dimensions. This prediction was subsequently verified for boundary-state quenches in critical spin chains~\cite{S_WAK26}, where conformal boundary states can be readily expressed with lattice representatives and critical lattice Hamiltonians approximate the conformal theory, $H_{\rm crit} \sim H_{\rm CFT}$. 

Moreover, the boundary-state quench prescription was extended
to shallow quenches from thermal states of physical,
near-critical Hamiltonians. In particular, these initial ensembles take the form
\begin{equation}
    \rho_0 = \frac{1}{Z}e^{-\beta(H_{\rm crit}+gH')},
    \qquad H' = J\int dr\,\Psi(r),
\end{equation}
where $\Psi$ is a perturbing field of scaling dimension
$x_\Psi$. Here, ``shallow'' quenches require
$|g| \ll (\beta J)^{x_\Psi-2}$, allowing the initial state
to be treated perturbatively around the critical thermal
ensemble. For these quenches, the same asymptotic decay
rates are recovered, albeit with a modified scaling form
containing a linear-in-$t$ term,
\begin{equation}
    \langle\Phi(t)\rangle_1
    \sim g\,\delta_{\Psi\Phi}\,\beta^{2-2x_\Phi}
    \left(A_\Phi+B_\Phi t/\beta\right)
    e^{-2\pi x_\Phi t/\beta}.
    \label{eqn:g^1}
\end{equation}
Here, $A_{\Phi}\sim  1 + \sin(\pi x_\Phi)\left[x_\Phi^{-1}-\gamma_E -\pi \csc(\pi x_\Phi) -\psi(1-x_\Phi)\right]/\pi$ and $B_{\Phi} \sim 2\sin(\pi x_\Phi )$ are universal constants, with $\psi(x)=\Gamma'(x)/\Gamma(x)$ the digamma function. 
The term $\sim t e^{-2 \pi x t/\beta}$ is due to the propagation of entangled quasiparticles and subsequent accumulation of correlations across their corresponding light cones.

There is a closely related construction to the
Calabrese--Cardy state in SYK. The
Kourkoulou--Maldacena states are
\begin{equation}
    |\psi_0\rangle\propto
    e^{-\beta H_{\rm SYK}/2}|\psi_0^*\rangle,
\end{equation}
where $|\psi_0^*\rangle$ is a Majorana-pairing state
satisfying
$(\chi_{2j-1}-i\chi_{2j})|\psi_0^*\rangle=0$
~\cite{S_Kourkoulou_Maldacena_2017}.
At leading order in large $N$, the diagonal
Green's function takes the same form as the thermal
correlator,
\begin{equation}
    i\langle\chi_j(t_1)\chi_j(t_2)\rangle
    \sim
    \left[
    \frac{\pi}
    {\beta J\sinh[\pi(t_1-t_2)/\beta]}
    \right]^{2\Delta}.
\end{equation}
In contrast, the off-diagonal correlator retains
memory of the initial pairing state,
\begin{equation}
    i\langle \chi_{2j-1}(t_1)\chi_{2j}(t_2)\rangle\sim
    \left[
    \frac{(\pi/\beta J)^2}
    {\cosh(\pi t_1/\beta)
     \cosh(\pi t_2/\beta)}
    \right]^{2\Delta}\xrightarrow[t_1=t_2=t]{t\gg \beta/2\pi}
    (\beta J)^{-4\Delta}
    e^{-4\pi\Delta t/\beta},
    \label{eq:KM}
\end{equation}
where its late-time, equal-time decay rate encodes the fermion scaling dimension $\Delta$. In the main paper we use a mass-deformed thermal ensemble to access this pairing channel without preparing an imaginary-time-evolved boundary state~\cite{S_NosakaNumasawa2020}. The late-time rate is the same as in Eq.~\eqref{eq:KM}, while the linear-in-$t$ prefactor obtained for the $(1+1)$D shallow quench is absent.

\subsection{Shallow quenches of the SYK conformal spectrum }\label{sec:syk}

\subsubsection{Large-$N$ saddle and singlet bilinear spectrum}
\label{sec:sykspectrum}

Integrating out the fermions in the disorder-averaged
SYK model gives an effective action in terms of the
bilocal Green's function $G(\tau_1,\tau_2)$ and
self-energy $\Sigma(\tau_1,\tau_2)$,
\begin{equation}
-\frac{S[G,\Sigma]}{N}
=\ln\operatorname{Pf}[-\partial_\tau-\Sigma]
-\frac12\int_0^\beta d\tau_1\,d\tau_2
\left[\Sigma_{12}G_{12}-\frac{J^2}{4}G_{12}^4\right],
\label{eq:sykaction}
\end{equation}
where the subscripts denote the two time arguments
and $\operatorname{Pf}$ denotes the Pfaffian.
The large-$N$ saddle-point equations are given in
Eq.~(B1) of the main text, with Fourier convention
$G(i\omega_n)=\int_0^\beta d\tau\,e^{i\omega_n\tau}G(\tau)$,
where $\omega_n$ are fermionic Matsubara frequencies.
In the conformal regime, neglecting the derivative
term yields
the conformal solution~\cite{S_Maldacena_Stanford_2016,S_Rosenhaus_2019}
\begin{equation}
G_c(\tau)=b^\Delta
\left[\frac{\pi}{\beta J\sin(\pi\tau/\beta)}\right]^{2\Delta},
\qquad 0<\tau<\beta.
\label{eq:sykconformal}
\end{equation}
At finite $\beta J$, the derivative term breaks the
emergent reparameterization symmetry, introducing
corrections to the conformal solution.
The operators governing these corrections are encoded
in the fermion four-point function, since the
operator-product expansion of two Majorana fermions
contains the tower of singlet bilinears.
At large $N$,
\begin{equation}
\frac{1}{N^2}\sum_{i,j}
\langle\mathcal T\,
\chi_i(\tau_1)\chi_i(\tau_2)
\chi_j(\tau_3)\chi_j(\tau_4)\rangle =
G(\tau_{12})G(\tau_{34})
+\frac{1}{N}\mathcal F(\tau_1,\tau_2,\tau_3,\tau_4)
+\cdots,
\end{equation}
where $\tau_{ij}=\tau_i-\tau_j$ and $\mathcal F$
encodes the leading connected correlations.
In the conformal limit, $\mathcal F$ is obtained
by resumming ladder diagrams,
\begin{equation}
    \mathcal F
=\mathcal F_0+\mathcal K_c\mathcal F_0
+\mathcal K_c^2\mathcal F_0+\cdots=(1-\mathcal K_c)^{-1}\mathcal F_0,
\end{equation}
where $\mathcal F_0$ is the zero-rung contribution
and $\mathcal K_c$ is the integral kernel generating each
additional rung. Diagonalizing $K_c$ in the singlet sector gives
the eigenvalue
\begin{equation}
k_{\rm S}(h)=
-\frac32
\frac{\tan\left[\frac{\pi}{2}
(h-\frac12)\right]}{h-\frac12}.
\label{eq:syksingletkernel}
\end{equation}
The condition $k_{\rm S}(h)=1$ determines the singlet bilinear
dimensions $h_n$ (Table~I of the main text)~\cite{S_Maldacena_Stanford_2016}.
The corresponding operators have schematic microscopic
representatives
$O_{h_n}\sim\sum_i\chi_i\partial_\tau^{2n+1}\chi_i$,
with their infrared structure determined by the
conformal kernel eigenfunctions
~\cite{S_Gross_Rosenhaus_2017,S_Gross_Rosenhaus_2017c,S_Tikhanovskaya_Guo_Sachdev_Tarnopolsky_2021}.

The low-energy SYK theory can thus be organized
as a conformal theory perturbed by irrelevant
bilinears [Eq.~(5) of the main text], whose
dimensionless couplings $u_n$ are determined by
the UV theory. Each operator generates corrections of order $(\beta J)^{1-h_n}$, providing a systematic expansion around the conformal limit~\cite{S_Cruz_Tarnopolsky_2023}.
The $h_0=2$ sector is exceptional: it describes the reparameterization soft mode governed by the
Schwarzian effective action rather than an ordinary conformal primary.
Its effect on the stationary thermal background
and effective temperature is discussed in
Sec.~\ref{sec:h0}. The remaining bilinears contribute to the nonequilibrium Green's function through their three-point correlations with two Majorana fermions, as we now discuss.

\subsubsection{Conformal profile of a bosonic channel}
\label{sec:Fh}

We now consider the full conformal relaxation profile of a bosonic primary $O_h$ of scaling dimension $h$, specializing Eqs.~(A6) and (A7) of the main text to $\Phi=O_h$ and $\Psi=\chi$. For $t_a>0$, each sine factor in the three-point function admits the convergent expansion
\begin{equation}
    \left[\sin\!\left(\frac{\pi(\tau+it_a)}{\beta}\right)\right]^{-h}
    =\left(\frac{2}{i}\right)^h e^{-\pi h t_a/\beta}e^{i\pi h\tau/\beta}
    \sum_{m=0}^{\infty}\frac{(h)_m}{m!}e^{-2\pi m t_a/\beta}e^{2\pi i m\tau/\beta},
    \label{eq:channel-sine-expansion}
\end{equation}
where $(h)_m$ is the rising Pochhammer symbol. Introducing $t=(t_1+t_2)/2$, $\delta t=t_1-t_2$, $x=t/\beta$ and $s=e^{-\pi\delta t/\beta}$, and integrating term by term, we obtain
\begin{equation}
    \delta G_h(t_1,t_2)\sim g_n (\beta J)^{1-2\Delta - h}\left[\sinh\!\left(\frac{\pi\delta t}{\beta}\right)\right]^{h-2\Delta} F_h(x;s).
    \label{eq:channel-full-response}
\end{equation}
The full conformal profile is
\begin{equation}
    F_h(x;s)=\sum_{k=0}^{\infty}c_k(s)e^{-2\pi(h+k)x},
    \qquad
    c_k(s)=\frac{h}{h+k}\sum_{a=0}^{k}\frac{(h)_a(h)_{k-a}}{a!(k-a)!}\,s^{2a-k}.
    \label{eq:Fh}
\end{equation}
The series converges for $t_1,t_2>0$ and recovers Eq.~(A8) of the main text for $t_1,t_2\gg\beta/(2\pi)$. To first subleading order,
\begin{equation}
    F_h(x;s)=e^{-2\pi hx}\left[1+\frac{h^2}{h+1}(s+s^{-1})e^{-2\pi x}+O(e^{-4\pi x})\right].
    \label{eq:channel-first-descendant}
\end{equation}
\subsubsection{Auxiliary baths and the preparation kernel}\label{sec:kernel}\label{sec:prep}\label{sec:continuum}\label{sec:dimer}

Different auxiliary baths allow us to vary the overlap of the initial state with the conformal bilinear channels without changing the post-quench Hamiltonian. Integrating out the auxiliary modes of $H_{\rm aux}$ [Eq.~(8) of the main text] modifies the retarded Dyson equation,
\begin{equation}
    [G^R(\omega)]^{-1}=\omega-\Sigma^R(\omega)+K^R(\omega),
    \label{eq:bathDyson}
\end{equation}
where the preparation kernel of Eq.~(B2) of the main text admits the spectral representation
\begin{equation}
    K^R(\omega)=\int_0^\infty d\epsilon\,\rho_{\rm f}(\epsilon)\frac{\omega+i0^+}{\epsilon^2-(\omega+i0^+)^2},
    \label{eq:Kbath}
\end{equation}
with $\rho_{\rm f}(\epsilon)=\sum_k v_k^2\delta(\epsilon-\epsilon_k)\geq0$ for discrete baths. The continuum limit replaces this sum with a smooth spectral density, related to the kernel by $\rho_{\rm f}(\epsilon)=2\,\operatorname{Im}K^R(\epsilon)/\pi$ for $\epsilon>0$.

For a single undamped dimer with energy $M$, $\rho_{\rm f}(\epsilon)=v^2\delta(\epsilon-M)$. At positive Matsubara frequencies, its kernel admits the expansion
\begin{equation}
    K_{\rm dim}^R(i\omega_n)=\frac{iv^2\omega_n}{M^2+\omega_n^2}=\frac{iv^2}{M^2}\omega_n-\frac{iv^2}{M^4}\omega_n^3+O(v^2\omega_n^5/M^6).
    \label{eq:dimMatsubara}
\end{equation}
The first term modifies the kinetic term, while higher derivatives have overlap with the higher bilinear channels of Sec.~\ref{sec:sykspectrum}.

The continuum kernel of Eq.~(B4) of the main text has spectral density
\begin{equation}
    \rho_{\rm f}(\epsilon)=\frac{8v^2M}{\pi}\frac{\epsilon^2(\epsilon^2-M^2)^2}{(\epsilon^2+M^2)^4},
    \label{eq:rhof}
\end{equation}
which is nonnegative and vanishes quadratically at low energies. The kernel is causal, with a fourth-order pole at $\omega=-iM$. By construction, it satisfies the moment-matching conditions of Eq.~(B3) of the main text, reproducing the UV tail $K^R(\omega)\sim-v^2/\omega$ and leading IR behavior $K^R(\omega)\sim(v^2/M^2)\omega$ of the undamped dimer. Beyond leading order,
\begin{equation}
    K_\infty^R(\omega)=\frac{v^2}{M^2}\omega+4i\frac{v^2}{M^3}\omega^2-11\frac{v^2}{M^4}\omega^3+O(\omega^4).
    \label{eq:Kinfseries}
\end{equation}
Both kernels are irrelevant perturbations of the SYK IR fixed point, since $\Sigma^R\sim\omega^{1/2}$ dominates their low-frequency contributions. This contrasts with a random-hopping perturbation, which can induce a crossover to Fermi-liquid behavior~\cite{S_BanerjeeAltman2017,S_SongJianBalents2017}.

To broaden the discrete auxiliary levels while maintaining a physical Gibbs-state preparation, we couple each dimer to a wide-band reservoir. Integrating out the reservoir generates a retarded self-energy $-i\kappa_k$, where $\kappa_k$ is the resulting linewidth of the $k$th dimer. The preparation kernel becomes
\begin{equation}
    K_\kappa^R(\omega)=\sum_{k=1}^{N_{\rm d}}v_k^2\frac{\omega+i\kappa_k}{\epsilon_k^2-(\omega+i\kappa_k)^2}.
    \label{eq:KR}
\end{equation}
The discrete mode energies and relative hybridization weights are listed in Table~\ref{tab:baths}. We take $\kappa_k=2\epsilon_k/15$, corresponding to $\kappa=0.1J$ for the single dimer. Unlike the undamped preparations, the broadened baths have a nonzero zero-frequency contribution, $K_\kappa^R(0)=i\sum_k v_k^2\kappa_k/(\epsilon_k^2+\kappa_k^2)$, so the inverse-square spectral moment diverges. The associated bath self-energy $\Sigma_{\rm bath}^R=-K_\kappa^R$ is formally relevant but remains small compared with the intrinsic SYK self-energy in the numerical regime considered.

\subsubsection{The soft sector and the thermal clock}\label{sec:h0}

The lowest singlet bilinear, with $h_0=2$, requires separate treatment from the ordinary primaries discussed above. It belongs to the nearly reparameterization-invariant sector of SYK and is closely related to the energy of the system, with the schematic bilinear $\sum_j\chi_j\partial_\tau\chi_j$ modifying the kinetic term of the large-$N$ saddle. Rather than simply generating an additional exponential decay with rate $4\pi/\beta$, the soft sector gives rise to a stationary shift of the thermal Green's function and a correction to the thermal scale governing the decaying channels.

After the quench, the conserved energy of the SYK Hamiltonian determines the effective inverse temperature $\beff$ of the final thermal state. The stationary contribution in Eq.~(9) of the main text is then
\begin{equation}
    C_{\rm th}(\delta t)=G_{\beff}(\delta t)-G_\beta(\delta t).
    \label{eq:softstationary}
\end{equation}
For small temperature shifts, linearizing the conformal Green's function at fixed $\delta t$, $C_{\rm th}(\delta t)\simeq-\delta\beta\,\partial_\beta G_c(\delta t;\beta)$, gives
\begin{equation}
    C_{\rm th}(\delta t)\simeq -2\Delta G_c(\delta t;\beta)(y\coth y-1)\frac{\delta\beta}{\beta},
    \label{eq:softstationarylinear}
\end{equation}
where $y=\pi\delta t/\beta$ and $\delta\beta=\beta-\beff$.

The soft sector also influences the decaying channels through mixed higher-order responses [Eq.~(B5) of the main text]. Approximating the energy-associated component of a soft insertion by a Hamiltonian insertion, the corresponding mixed four-point function is related to the thermal derivative of the three-point function governing the linear response,
\begin{equation}
    \langle H_{\rm SYK}O_{h_n}(-i\tau)\chi(t_1)\chi(t_2)\rangle_{\beta,\mathrm{conn}}=-\partial_\beta\langle O_{h_n}(-i\tau)\chi(t_1)\chi(t_2)\rangle_{\beta,\mathrm{conn}}.
\end{equation}
Interpreting the energy-associated soft response as a shift of the thermal background, the leading mixed correction takes the form $-\delta\beta\,\partial_\beta\delta G_{h_n}^{(1)}$, where $\delta G_{h_n}^{(1)}$ is the linear response of the $h_n$ channel. This generates the secular term of Eq.~(B6) of the main text. Further soft-sector insertions are expected to exponentiate this correction, motivating the replacement $x=t/\beta\to t/\beff$ in the conformal profiles. We retain the initial $\beta$ in the relative-time dependence and amplitude scaling. The numerical calibration of $\beff$ is discussed in Sec.~\ref{sec:thermocal}.

\subsection{KKTZ: conformal dimensions and finite-temperature corrections}\label{sec:kktztheory}

\subsubsection{The inter-flavor channel}
As in single SYK, the scaling dimensions of bilinear operators in KKTZ are obtained from the connected four-point ladder kernel. In the diagonal large-$N$ saddle, both flavors have the same conformal propagator, with interaction scale $J_{\rm eff}=J\sqrt{1+3\alpha^2}$. The ladder kernel is a matrix in flavor space, with eigenvectors classified by their flavor-exchange symmetry and derivative parity~\cite{S_Kim_Klebanov_Tarnopolsky_Zhao_2019}.

The operator $Q$ belongs to the antisymmetric inter-flavor channel with even derivative parity. The corresponding conformal eigenvalue is
\begin{equation}
    k_Q(h;\alpha)=\frac{6\alpha(1-\alpha)}{1+3\alpha^2}g_S(h),\qquad
    g_S(h)=-\frac{1}{2}\frac{\tan[\frac{\pi}{2}(h+\frac12)]}{h-\frac12}.
    \label{eq:kktzchannelkernel}
\end{equation}
The lowest solution of $k_Q(h;\alpha)=1$ determines $h_Q(\alpha)$. Expanding this condition about $(\alpha,h)=(0,1/2)$ and $(1/3,1)$ gives the limiting behavior quoted in the main text.

\subsubsection{Conformal normalization and the $Q^2$ coupling}

The rate correction in Eq.~(C4) of the main text determines only the product $\lambda_{Q^2}C_Q$. We extract $C_Q$ from the quench response amplitude and obtain an independent estimate of $\lambda_{Q^2}$ from the static susceptibility.

The imaginary-time integral of the conformal $Q$ correlator yields the profile $F_h(x;1)$ of Eq.~\eqref{eq:Fh}. Retaining the first subleading term motivates the fitting form $Q(t)\simeq-(\mu/J)A_Q(\beta J)e^{-2\pi ht/\beta}[1+2h^2/(h+1)e^{-2\pi t/\beta}]$, where $A_Q$ and $h$ are fitting parameters. In the conformal limit, $h\to h_Q$ and
\begin{equation}
    A_Q(\beta J)(\beta J)^{\omega_\alpha}\longrightarrow K(h_Q)C_Q,\qquad K(h)=\frac{(2\pi)^{2h}\sin(\pi h)}{\pi h},
    \label{eq:kktzamplitudenorm}
\end{equation}
where $\omega_\alpha=2h_Q-1$. Extrapolating the rescaled amplitude to the conformal limit therefore determines $C_Q$, from which the dynamical estimate $\lambda_{Q^2}^{\rm dyn}$ follows directly from Eq.~(C4) of the main text.

An independent determination follows from the static susceptibility. The zero-frequency conformal susceptibility takes the form $-JG^R_{Q,c}(0)=B(\beta J)^{-\omega_\alpha}$. Expanding the double-trace resummation of Eq.~(C2) of the main text and allowing for an additive, temperature-independent contact contribution gives
\begin{equation}
    Q(0)=-\frac{\mu}{J}\left(A_{\rm st}+B(\beta J)^{-\omega_\alpha}+B_2(\beta J)^{-2\omega_\alpha}+\cdots\right),
    \label{eq:kktzstaticexpansion}
\end{equation}
with $\lambda_{Q^2}^{\rm st}=B_2/B^2$. Agreement between the static and dynamical determinations provides an independent test of the double-trace description. Other irrelevant deformations can generate corrections of order $(\beta J)^{-1}$, which decay more slowly than $(\beta J)^{-2\omega_\alpha}$ for $h_Q>3/4$. We test the sensitivity of the extracted coupling to this alternative temperature dependence in Sec.~\ref{sec:kktzfits}.

\subsubsection{UV-controlled relaxation near $\alpha=1/3$}

At $\alpha=1/3$, the enhanced $U(1)$ symmetry implies $[H_{\rm KKTZ}(1/3),Q]=0$. The relaxation rate must therefore vanish as $\alpha\to1/3$ at fixed temperature, rather than approach the conformal prediction $2\pi h_Q/\beta$. Writing $\epsilon=1/3-\alpha$, we expand the Hamiltonian about the symmetry-enhanced point as $H_{\rm KKTZ}(\alpha)=H_*+\epsilon V+O(\epsilon^2)$, where $H_*=H_{\rm KKTZ}(1/3)$. Since $[H_*,Q]=0$, the charge dynamics obey $\dot Q=i\epsilon[V,Q]+O(\epsilon^2)$. Standard perturbative arguments for weakly broken conservation laws then predict a relaxation rate quadratic in the symmetry-breaking perturbation, $\Gamma_Q\propto\epsilon^2$, provided the corresponding equilibrium correlations are regular and nonzero.

The remaining degrees of freedom act as an internal thermal bath for the nearly conserved charge, and its relaxation rate can increase with temperature. To account for this residual temperature dependence, we parameterize the UV-controlled relaxation rate in units of $J_{\rm eff}$,
\begin{equation}
    \Gamma_Q=J_{\rm eff}\left(\Gamma_{\rm UV}+\frac{b_{\rm UV}}{\beta J}\right).
    \label{eq:kktzuvfit}
\end{equation}
Both $\Gamma_{\rm UV}$ and $b_{\rm UV}$ must vanish as $\alpha\to1/3$, where $Q$ becomes exactly conserved. The second term accounts phenomenologically for thermally enhanced charge relaxation rather than an additional conformal decay channel.

\section{Numerical methods and convergence}\label{sec:numerics}

\subsection{Equilibrium preparation}\label{sec:eq}\label{sec:eqkb}

We obtain the initial Green's functions by solving the equilibrium large-$N$ Schwinger--Dyson equations for the pre-quench Hamiltonian in frequency space. With our positive imaginary-time Green's-function convention and Fourier transform $G(i\omega_n)=\int_0^\beta d\tau\,e^{i\omega_n\tau}G(\tau)$, analytic continuation gives $G(i\omega_n)=-G^R(i\omega_n)$ for $\omega_n>0$. The greater Green's function follows from the equilibrium fluctuation--dissipation relation,
\begin{equation}
    A(\omega)=i[G^R(\omega)-G^A(\omega)],\qquad iG^>(\omega)=[1-n_F(\omega)]A(\omega),
    \label{eq:sykspectral}
\end{equation}
where $n_F(\omega)$ is the Fermi--Dirac distribution at inverse temperature $\beta$. For physical preparations, the diagonal spectral functions are nonnegative and satisfy $A_{aa}(\omega)=A_{aa}(-\omega)$ and $\int d\omega\,A_{aa}(\omega)/(2\pi)=1$.

For single SYK, the auxiliary modes enter through the retarded Dyson equation~\eqref{eq:bathDyson}. The formal source deformations of Sec.~\ref{sec:deltaprep} need not correspond to physical Gibbs states, and we therefore do not impose spectral positivity. In the presence of the pairing mass $\mu$, we retain the off-diagonal Green's functions between paired Majoranas, which determine $P(t)$.

For KKTZ, the Green's function and self-energy are $2\times2$ matrices in flavor space, with equilibrium Dyson equation
\begin{equation}
    G^R(\omega)=\left[(\omega+i\eta_R)\mathbf 1-h_\mu-\Sigma^R(\omega)\right]^{-1},
\end{equation}
where $h_\mu=i\begin{psmallmatrix}0&\mu\\-\mu&0\end{psmallmatrix}$ represents the inter-flavor source. We retain the off-diagonal interaction self-energy in the sourced equilibrium solution. The inter-flavor response is obtained from the equal-time off-diagonal correlator, $\langle Q(t)\rangle=-\operatorname{Re}G^>_{12}(t,t)$.

In both models, we solve the equilibrium equations on a real-frequency grid with cutoff $\omega_{\max}=36J$, spacing $\Delta\omega=0.1/\beta$ and fixed retarded regulator $\eta_R=10^{-6}J$. Fourier transformation and interpolation onto the real-time grid provide the initial two-time correlators.

\begin{figure}
\centering
\includegraphics[width=\textwidth]{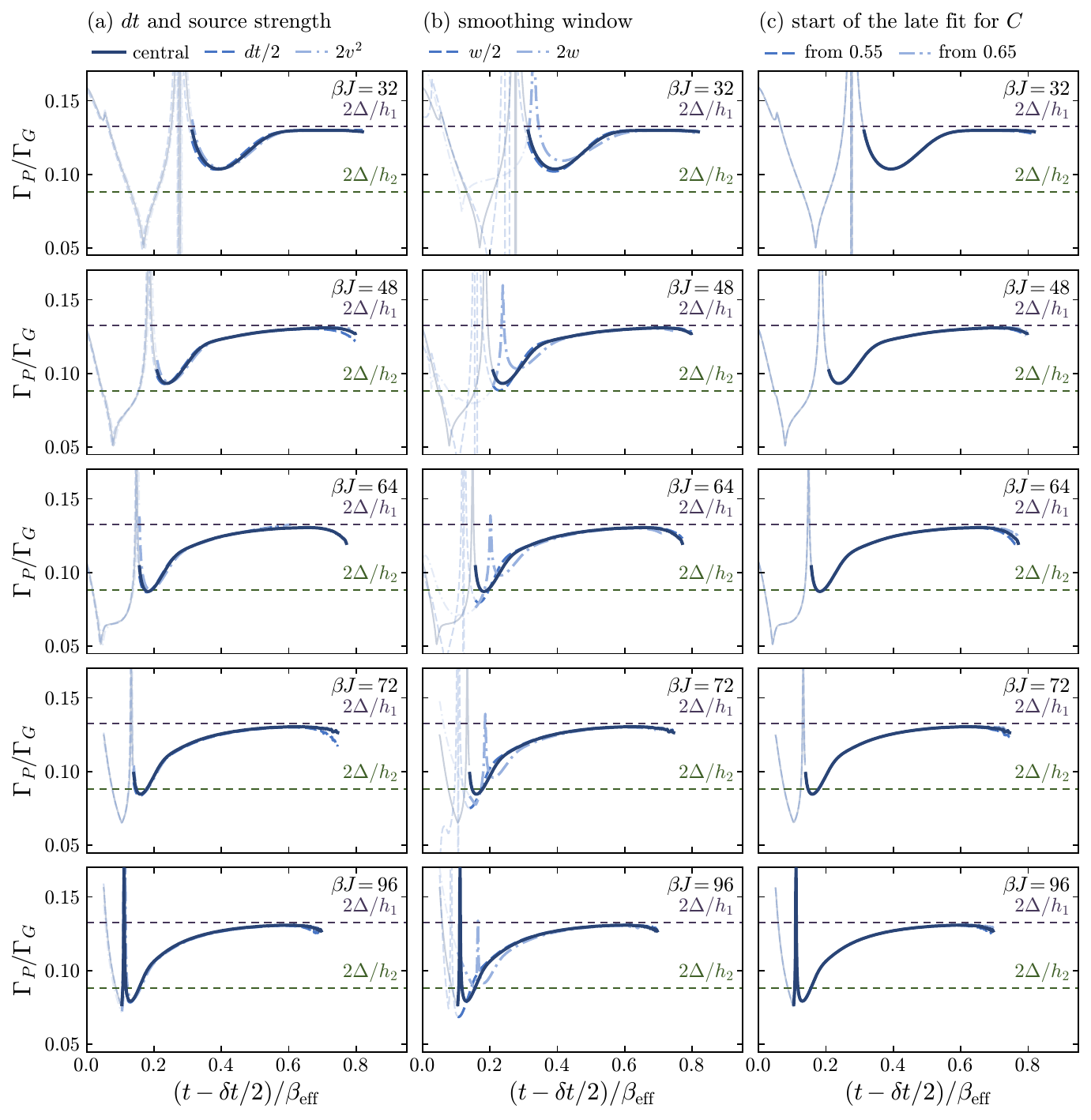}
\caption{Convergence of $\Gamma_P/\Gamma_G$ at $\beta J=32,48,64,72,96$, after null-state subtraction, under variations in (a) time step and source strength, (b) smoothing window, and (c) starting time of the stationary-background fit. The variants use $dt/2$ ($3dt/4$ at $\beta J=96$), $2v^2$ (and $2\mu$), $w/2$ or $2w$, and background fits starting at $t/\beff=0.55$ or $0.65$ instead of $0.6$. Rows $\beta J=32$--$64$ use $v^2/J^2=3.96\times10^{-4}$; rows $72,96$ use $1.98\times10^{-4}$ and $\delta t/\beta=0.27$. Horizontal lines denote the conformal limits. Traces are faded before $J(t-\delta t/2)=10$ and truncated near the numerical floor or at the end of the central trace. Here $\beff$ is calibrated from the pairing decay.}
\label{fig:sykconv}
\end{figure}
\subsection{Kadanoff--Baym evolution}\label{sec:kb}\label{sec:transient}

Following the quench, we evolve the greater Green's function under the post-quench Hamiltonian using the Kadanoff--Baym equations~\cite{S_Eberlein_Kasper_Sachdev_Steinberg_2017},
\begin{equation}
    i\partial_{t_1}G^>(t_1,t_2)=\big(\Sigma^R\circ G^>+\Sigma^>\circ G^A\big)(t_1,t_2),\qquad
    -i\partial_{t_2}G^>(t_1,t_2)=\big(G^R\circ\Sigma^>+G^>\circ\Sigma^A\big)(t_1,t_2),
    \label{eq:sykKBE}
\end{equation}
where $\circ$ denotes time convolution. The single-SYK greater self-energy is $\Sigma^>(t_1,t_2)=-J^2[G^>(t_1,t_2)]^3$, with the corresponding flavor-matrix structure for KKTZ. We retain the full pre-quench history in the convolutions, advancing successive rows and columns of the two-time Green's function using a second-order predictor--corrector scheme and trapezoidal integration.

To resolve weak decaying signals in single SYK, we evolve the difference $\delta G(t_1,t_2)=G(t_1,t_2)-G_{\rm ref}(t_1-t_2)$, where $G_{\rm ref}$ is the undeformed equilibrium Green's function at the initial temperature. The self-energy is expressed exactly in terms of $G_{\rm ref}+\delta G$, avoiding subtraction of nearly equal propagators after evolution.

The reference state is not exactly stationary under the discretized evolution, resulting in a small numerical transient with an offset of order $2\times10^{-4}$. We remove this contribution by subtracting an independently evolved null state with the same time step and reference equilibrium state. 

\subsection{Numerical convergence}\label{sec:convergence}

For single SYK, Fig.~\ref{fig:sykconv} shows the stability of the rate ratio $\Gamma_P/\Gamma_G$ under variations in time step, quench strength, smoothing window and stationary-background fit. The late-time plateau varies by less than $1\%$ over the principal analysis choices, within the reliable overlap of the traces. At larger $\beta J$, the finer-step traces become noise-limited earlier. The complete-profile fits are likewise stable under source-strength variation.

\begin{figure}
\centering
\includegraphics[width=\textwidth]{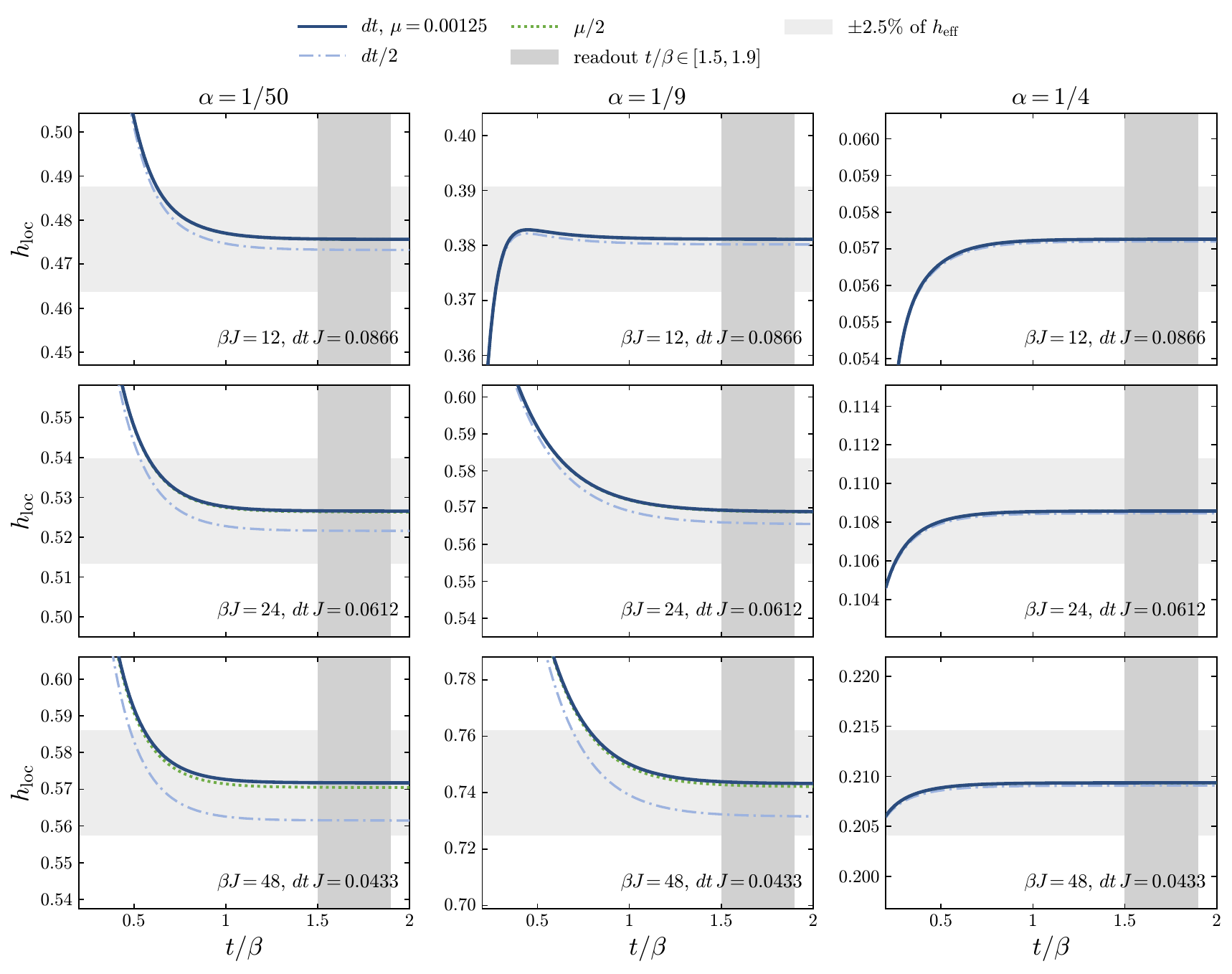}
\caption{Convergence of the local exponent $h_{\rm loc}(t)=-(\beta/2\pi)d\ln|Q(t)|/dt$ at $\beta J=12,24,48$ (rows) and $\alpha=1/50,1/9,1/4$ (columns). The central runs (time step $dt$, $\mu=1.25\times10^{-3}J$) are compared with runs at half the time step or half the source strength. The dark band denotes the averaged readout interval; the light band denotes $\pm2.5\%$ of $h_{\rm eff}$.}
\label{fig:kktzconv}
\end{figure}

In KKTZ, Fig.~\ref{fig:kktzconv} shows the stability of the local decay exponent under time-step and source-strength variation. For the fixed-$h_Q$ infrared fits of main-text Fig.~3(b), halving the time step changes $c_{\rm IR}$ by $1$--$3\%$. Varying the fitted temperature window changes $c_{\rm IR}$ by $1$--$4\%$ for $1/50\leq\alpha\leq1/25$ and by at most $20\%$ for $1/18\leq\alpha\leq1/9$. This window dependence is included in the reported uncertainties. For the two-parameter UV fits, halving the time step changes $b_{\rm UV}$ by at most $1\%$.

\section{Single SYK: numerical results}\label{sec:sykresults}

\subsection{Energy conservation and the thermal clock}\label{sec:thermocal}

\begin{figure}
\centering
\includegraphics[width=\textwidth]{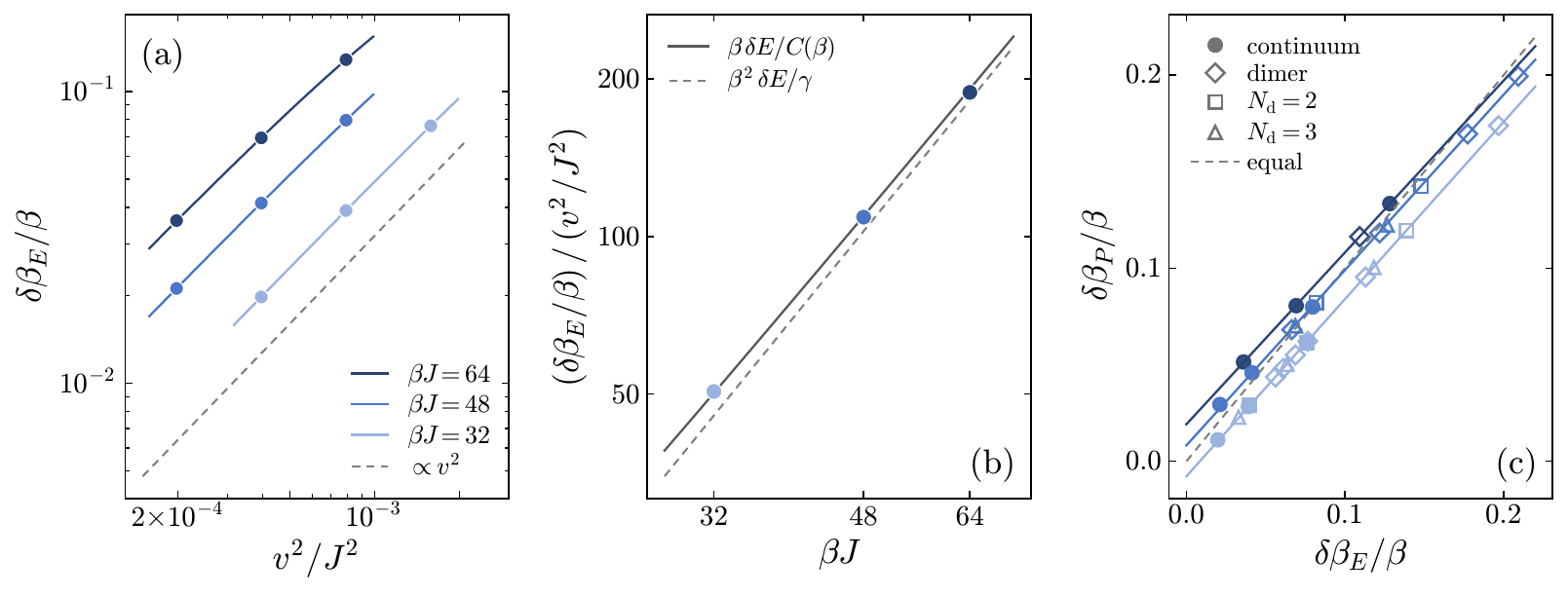}
\caption{Comparison of the thermal clocks in single SYK, with $\delta\beta_E=\beta-\beffE$ and $\delta\beta_P=\beta-\beffP$. (a) Relative temperature shift $\delta\beta_E/\beta$ versus coupling $v^2/J^2$ for the continuum bath ($M=0.75J$) at $\beta J=32,48,64$. Solid lines include a small quadratic correction in $v^2$; the dashed line is proportional to $v^2$. (b) Heating per unit coupling, $(\delta\beta_E/\beta)/(v^2/J^2)$, grows approximately as $(\beta J)^{1.9}$. The predictions of Eq.~\eqref{eq:softspecificheat} use the measured injected energy and either the specific heat obtained from the equilibrium equation of state (solid) or its Schwarzian low-temperature form (dashed). (c) Comparison of $\delta\beta_P/\beta$ and $\delta\beta_E/\beta$ for all physical baths at $\beta J=32,48,64$, with colors as in (a). Lines are linear fits at each temperature; the dashed line denotes equality.}
\label{fig:g0}
\end{figure}

The energy of the post-quench SYK Hamiltonian in the initial state and during the subsequent evolution is evaluated as
\begin{equation}
    E_{\rm i}=-\frac{J^2}{4}\int_0^\beta d\tau\,G_{\rm i}(\tau)^4,
    \qquad
    E(t)=\frac{J^2}{2}\int_{-\infty}^t ds\,\operatorname{Im}[G^>(t,s)^4].
    \label{eq:sykenergyinitial}
\end{equation}
The imaginary-time and real-time evaluations of the initial energy agree within $2\times10^{-9}J$, with comparable accuracy in energy conservation during evolution. We determine $\beffE$ by matching the conserved energy to the equilibrium energy, $E_{\rm eq}(\beffE)=E_{\rm i}$. The same preparation strength produces a larger relative temperature shift at lower temperatures [Fig.~\ref{fig:g0}(a)]. This can be understood from the equilibrium specific heat: for small injected energies $\delta E$,
\begin{equation}
    \frac{\delta\beta_E}{\beta}\simeq\frac{\beta\,\delta E}{C(\beta)},
    \label{eq:softspecificheat}
\end{equation}
where $C(\beta)$ is the equilibrium specific heat. For $C(\beta)\simeq\gamma/(\beta J)$, with $\gamma=0.396$~\cite{S_Maldacena_Stanford_2016}, the relative temperature shift grows approximately as $(\beta J)^2$ for weakly temperature-dependent $\delta E$, consistent with Fig.~\ref{fig:g0}(b).

The pairing decay provides an independent conformal estimate of the thermal scale, $\beffP=4\pi\Delta/\Gamma_P$, with $\Gamma_P$ extracted from a linear fit to $\ln|P(t)|$ over $t/\beta\in[0.5,0.8]$. The two estimates agree closely [Fig.~\ref{fig:g0}(c)], although the pairing-based estimate is subject to corrections to the conformal decay law. Neither calibration is required for the rate ratio $\Gamma_P/\Gamma_G$. For the physical continuum quenches of Sec.~\ref{sec:fits}, the fitted stationary contribution agrees with the conformal prediction of Eq.~\eqref{eq:softstationary} to within $0.4\%$ at $\delta t=0.212\beta$ and $2\%$ at $\delta t=0.27\beta$ for $\beta J=48,72,96$.

\subsection{Dependence on the auxiliary bath}\label{sec:bathnumerics}\label{sec:prepresults}

\begin{figure}
\centering
\includegraphics[width=0.49\linewidth]{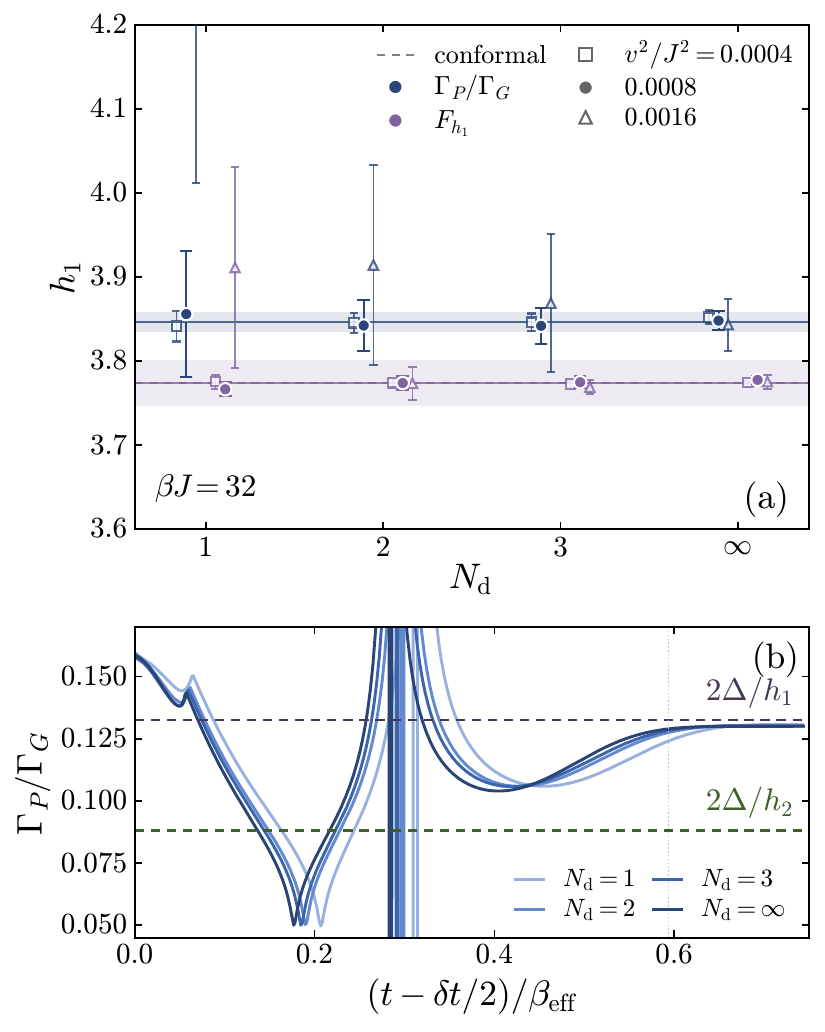}
\caption{Dependence of the leading SYK relaxation channel on the auxiliary bath at $\beta J=32$ ($M=0.75J$). (a) Dimension extracted from the $\Gamma_P/\Gamma_G$ plateau and the complete $F_{h_1}$ profile for $N_{\rm d}=1,2,3,\infty$ and couplings $v^2/J^2=3.96\times10^{-4},7.91\times10^{-4},1.58\times10^{-3}$ (rounded in the legend). The dashed line denotes the conformal value $h_1=3.7735$; horizontal lines and shaded bands mark the mean of each estimator and the systematic uncertainty common to all preparations (time step, thermal clock and relative time $\delta t$). (b) Rate ratio $\Gamma_P/\Gamma_G$ for each bath at $v^2/J^2=7.91\times10^{-4}$, with conformal references $2\Delta/h_1$ and $2\Delta/h_2$. Here $\beff$ is calibrated from the pairing decay.}
\label{fig:h1K}
\end{figure}

To test the preparation dependence of the extracted scaling dimensions, we compare the continuum bath with one, two or three broadened auxiliary dimers per Majorana. Before broadening, the discrete spectra in Table~\ref{tab:baths} satisfy the moment-matching conditions of Eq.~(B3) of the main text while retaining distinct frequency-dependent kernels. The extracted dimension is insensitive to the broadening: reducing the single-dimer linewidth changes $h_1$ by approximately $0.001$ at $\beta J=32$. Figure~\ref{fig:h1K} compares the dimensions extracted from the rate ratio $\Gamma_P/\Gamma_G$ and the complete conformal profile. At the largest coupling, $v^2/J^2=1.58\times10^{-3}$, the single-dimer preparation produces considerably more heating than the continuum ($\delta\beta_E/\beta\simeq0.2$ compared with $0.08$), taking it outside the weak-source regime. For weaker quenches, the extracted dimensions agree across all baths within numerical uncertainty, despite differences in the excitation amplitude of $O_{h_1}$.

\begin{table}
\centering
\begin{tabular}{@{}cll@{}}
\toprule
$N_{\rm d}$ & $\epsilon_k/J$ & $v_k^2/v^2$ \\
\midrule
$1$ & $0.75$ & $1$ \\
$2$ & $0.1782,\ 1.4118$ & $0.0412,\ 0.9588$ \\
$3$ & $0.1363,\ 0.4661,\ 2.0021$ & $0.0231,\ 0.0664,\ 0.9105$ \\
$\infty$ & continuum, Eq.~\eqref{eq:rhof} & -- \\
\bottomrule
\end{tabular}
\caption{Energies and relative hybridization weights of the auxiliary modes for $M=0.75J$.}
\label{tab:baths}
\end{table}

\subsection{Extraction of the conformal relaxation channels}
\label{sec:fits}

We extract $\Gamma_G$ from the logarithmic slope of the response after subtracting the stationary background, using a moving average of the logarithm with window $w=\beff/(3\pi)$. For $\Gamma_P$, we use the logarithmic slope between $t-\delta t/2$ and $t+\delta t/2$, without additional smoothing. We use $\beff=\beffP$ throughout the rate-ratio and exponential-fit analysis. The late-time ratio approaches $0.1295$, slightly below the conformal value $0.1325$ [main-text Fig.~2(b)], consistent with contributions from descendants.

For the two-exponential analysis of Appendix B of the main text, the leading rate is fitted over $(t-\delta t/2)/\beff\in[0.60,0.85]$, and the window is extended to $t/\beff\geq0.36$ to resolve the faster contribution. We use eight iterations of reweighted complex least squares, with inverse-magnitude weights regularized at the numerical floor. Weighted averages of the range midpoints in Table~\ref{tab:h}, using their half-widths as uncertainties and accounting for the additional spread across temperatures for $h_2$, give $h_1=3.825\pm0.013$ and $h_2=5.64\pm0.21$. Using $\beffE$ instead of $\beffP$ shifts these estimates by at most approximately $1.1\%$.

\begin{table}
\centering
\begin{tabular}{ccc}
\toprule
$\beta J$ & $h_1$ & $h_2$\\
\midrule
32 & $3.809$--$3.839$ & $4.92$--$5.48$\\
48 & $3.794$--$3.855$ & $5.75$--$6.47$\\
64 & $3.792$--$3.871$ & $5.52$--$5.89$\\
\bottomrule
\end{tabular}
\caption{Spread of the exponential-fit estimates for the null-subtracted responses under variations of the time step, quench strength and fitting window. At $\beta J=64$, 21 of the 36 variants are retained, with the remaining traces reaching the numerical floor before the fitting window.}
\label{tab:h}
\end{table}

Replacing the leading exponential with the full conformal profile of Eq.~\eqref{eq:Fh} gives $h_1=3.740$--$3.776$ for $\beta J=32$--$64$, within $0.9\%$ of the conformal value. Using $\beffP$ also in the relative-time variable $s$ changes the extracted dimension by at most $0.004$. For the single-family analysis of bath and source dependence, we fit over $t/\beffP\in[0.75,0.95]$, varying both bounds by $\pm0.05$, with inverse-magnitude weights computed after subtracting the late-time median ($t/\beffP\geq1.05$).

\begin{figure}
\centering
\includegraphics[width=0.5\linewidth]{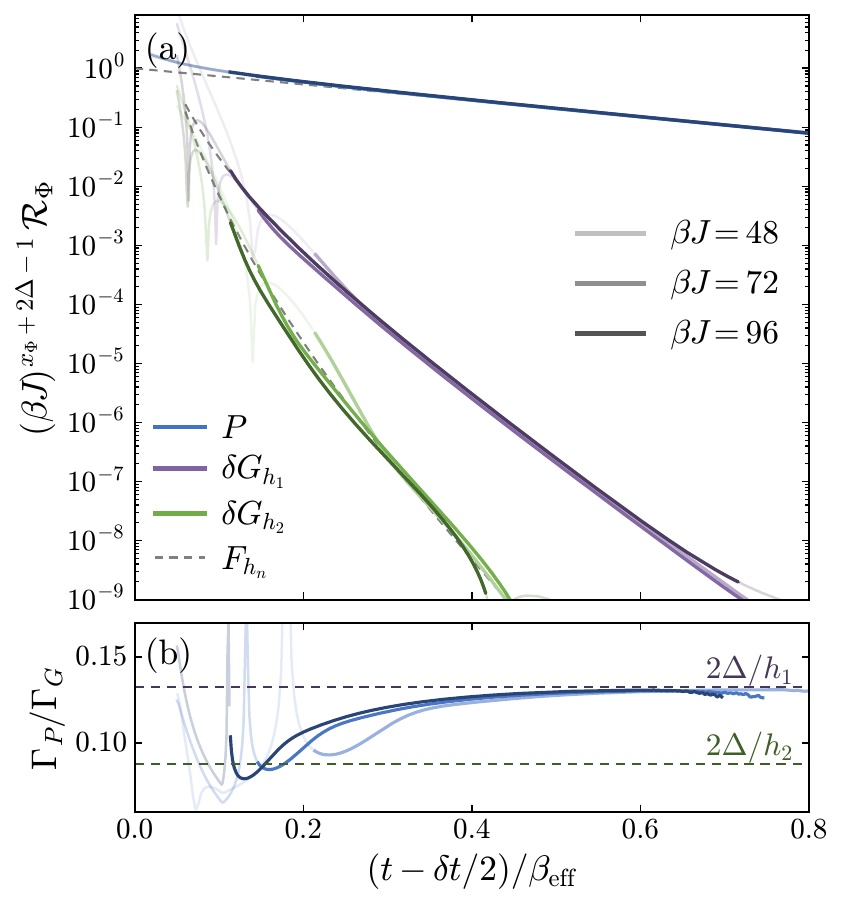}
\caption{Full conformal profiles for continuum quenches at $\beta J=48,72,96$ ($v^2/J^2=1.98\times10^{-4}$, $M=0.75J$, $\mu/J=3.1\times10^{-4}$, $\delta t=0.27\beta$), plotted against $(t-\delta t/2)/\beff$ ($\delta t=0$ for $P$). (a) Relaxation of $P$ and the contributions $\delta G_{h_1}$ and $\delta G_{h_2}$ extracted from the joint fit. Each channel is rescaled as in main-text Fig.~2(a) and normalized by a single amplitude $A_\Phi$ fitted across all temperatures. Dashed lines denote the conformal profiles. Curves are faded for $J(t-\delta t/2)\leq10$ and where the extracted contributions fall below the fit residual. (b) Corresponding rate ratio $\Gamma_P/\Gamma_G$. Here $\beff=\beffE$.}
\label{fig:h2profiles}
\end{figure}

Since $h_2\simeq5.68$ is close to the descendant dimension $h_1+2\simeq5.77$, we fit the response to the first two complete conformal families,
\begin{equation}
    \delta G(t_1,t_2)=C+A_1F_{h_1}(x;s)+A_2F_{h_2}(x;s),
    \label{eq:profilefit}
\end{equation}
with fixed conformal dimensions and $\beff=\beffE$. Fits to the real part of the response begin at $J(t-\delta t/2)=15$ for $\beta J=48$ and $20$ for $\beta J=72,96$, with weights proportional to $[|A_1F_{h_1}(x;s)|+|A_1F_{h_1}(0.5;s)|]^{-1}$. The faster contribution is consistent with both the conformal profile $F_{h_2}$ and its predicted temperature scaling [Fig.~\ref{fig:h2profiles}]. Using $\beffE$ rather than $\beffP$ improves both the fit residuals and the temperature scaling, highlighting the sensitivity of the subleading contribution to the thermal clock.

\subsection{Formal source deformations and evidence for $O_{h_2}$}\label{sec:engineered}\label{sec:deltaprep}

\begin{figure}[t]
\centering
\includegraphics[width=0.49\textwidth]{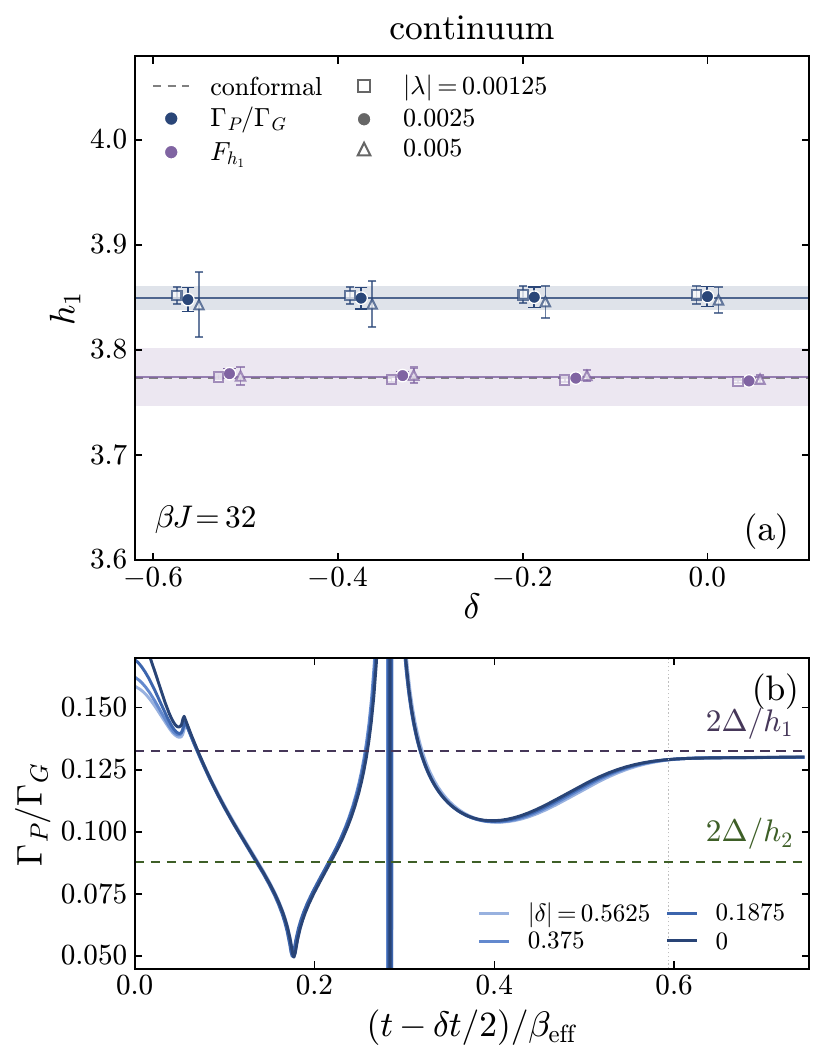}\hfill
\includegraphics[width=0.49\textwidth]{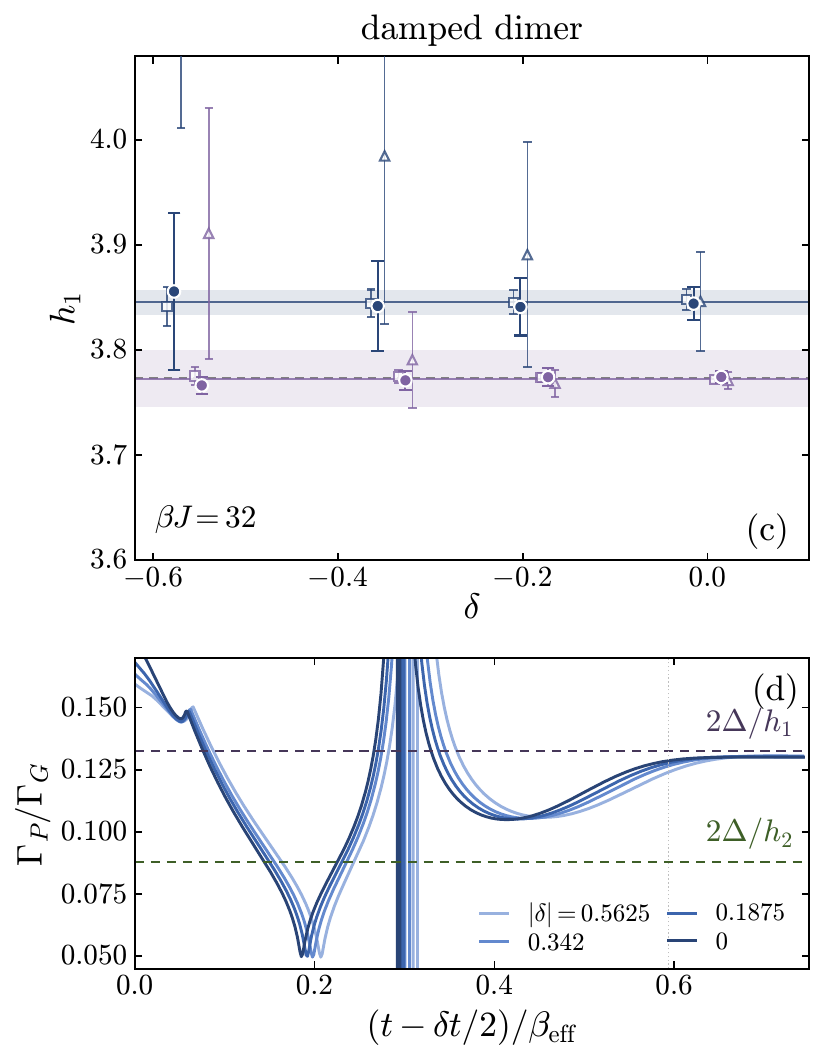}
\caption{Dependence of the leading relaxation channel on the formal source parameter $\delta$ at $\beta J=32$, for the continuum family of Eq.~\eqref{eq:Kdelta} [(a), (b)] and the deformed damped dimer of Eq.~\eqref{eq:Kdeltadim} [(c), (d)]. The physical bath corresponds to $\delta=-M^2/J^2=-0.5625$ in both cases. (a), (c) Dimensions extracted from the $\Gamma_P/\Gamma_G$ plateau and the complete $F_{h_1}$ profile at three source strengths (legend in (a)). The dashed line denotes $h_1=3.7735$; horizontal bands show the mean and common systematic uncertainty of each estimator. (b), (d) Rate ratio $\Gamma_P/\Gamma_G$ at $|\lambda|=2.5\times10^{-3}$ for different $\delta$, with horizontal lines denoting the conformal limits. Here $\beff=\beffP$.}
\label{fig:h1delta}\label{fig:h1dimer}
\end{figure}

\begin{figure}[t]
\centering
\includegraphics[width=0.85\textwidth]{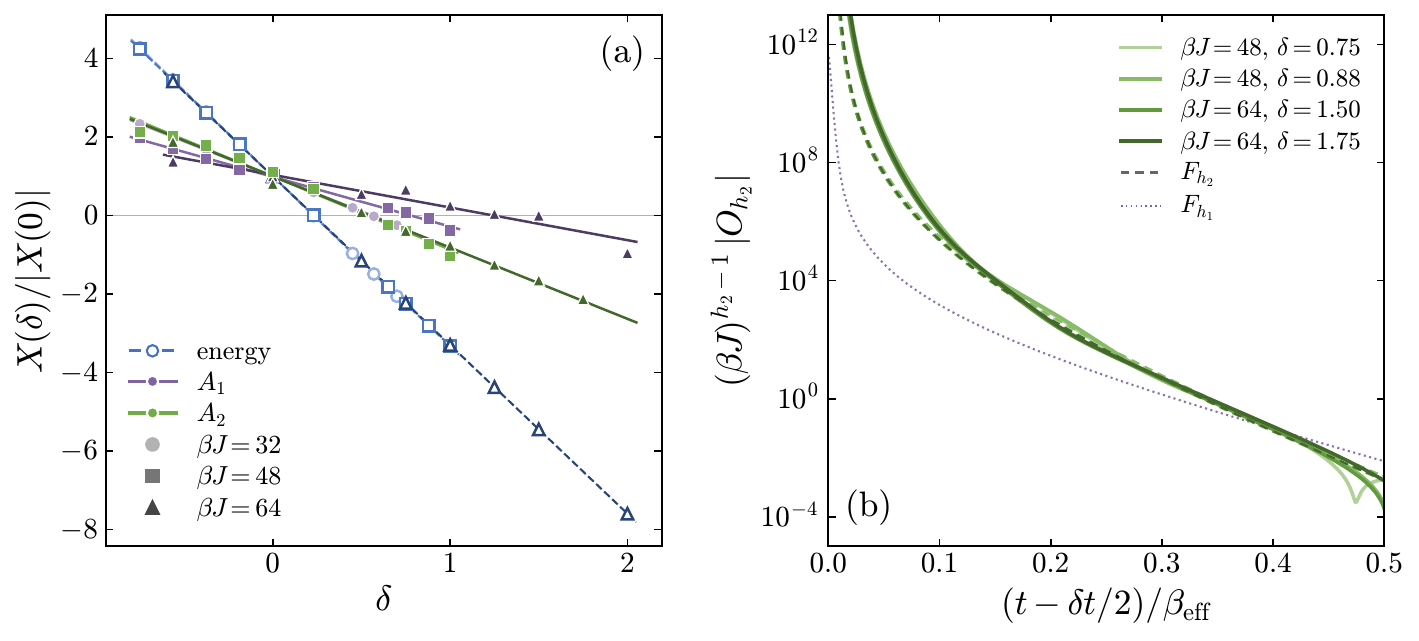}
\caption{Response to formal source tuning. (a) Injected energy and amplitudes $A_1$ and $A_2$ versus $\delta$, normalized by their magnitudes at $\delta=0$, at $\beta J=32,48,64$ (continuum family). The $A_1$ points are obtained from single-family fits extrapolated to $\lambda\to0$, while the $A_2$ points at $\beta J=48,64$ are obtained from two-family fits with $A_3$ fixed to its joint-fit value, using $|\lambda|=2.5\times10^{-3}$ at $\beta J=48$ and $1.25\times10^{-3}$ at $\beta J=64$ ($6.25\times10^{-4}$ for $\delta=1.25$--$1.75$). Signed amplitudes are projected onto their respective phases at $\delta=0$. Lines denote linear fits (energy, $A_1$) and joint fits ($A_2$). (b) Extracted subleading response $|D-C-A_1F_{h_1}-A_3F_{h_3}|$ near suppression of the leading family ($\delta=0.75,0.88$ at $\beta J=48$ and $1.50,1.75$ at $\beta J=64$), at $\delta t=2\beta/(3\pi)$. The response is rescaled by $(\beta J)^{h_2-1}/[|G_c(\delta t;\beta)||\delta-\delta_2|]$, where $\delta_2$ is the fitted suppression point at each temperature. Dashed and dotted lines denote the $F_{h_2}$ and $F_{h_1}$ profiles, respectively. The horizontal coordinate is $(t-\delta t/2)/\beffE$.}
\label{fig:engineered}
\end{figure}

To vary the overlaps with individual conformal families, we introduce formal preparation kernels that need not have a positive spectral density. For the continuum bath, we vary the relative strength of the linear term through
\begin{equation}
    K_\delta^R(\omega)=\lambda\left[\frac{\omega^3}{J^2}+\delta\omega\right]\left(\frac{M}{M-i\omega}\right)^4.
    \label{eq:Kdelta}
\end{equation}
For the damped dimer, we similarly take
\begin{equation}
    K_{\delta,{\rm dim}}^R(\omega)=\lambda\left[\frac{z^3}{J^2}+\delta z\right]\frac{M^4}{(M^2-z^2)^2},
    \label{eq:Kdeltadim}
\end{equation}
where $z=\omega+i\kappa$. Both physical preparations are recovered for $\lambda=-J^2v^2/M^4$ and $\delta=-M^2/J^2$. These formal sources vary the initial-state overlaps without changing the post-quench Hamiltonian. The extracted leading dimension remains close to $h_1$ as $\delta$ is varied [Fig.~\ref{fig:h1delta}], while the corresponding amplitude varies considerably. At linear order, the overlap with each conformal family is a linear functional of the preparation kernel, giving
\begin{equation}
    A_n(\beta,\delta)=\lambda[p_n(\beta)+\delta q_n(\beta)],
    \label{eq:Alin}
\end{equation}
where $p_n$ and $q_n$ are complex overlap coefficients. For real $p_n/q_n$, the amplitude vanishes at $\delta_n=-p_n/q_n$. Since all descendants of $O_{h_1}$ share the same amplitude $A_1$, tuning to $\delta_1$ suppresses the entire leading family. Distinct suppression points for the leading and faster contributions therefore provide evidence for distinct conformal families, although nonconformal mixing may contribute at finite $\beta J$. The injected energy and $A_1$ also have distinct suppression points [Fig.~\ref{fig:engineered}(a)], allowing heating to be suppressed while retaining a substantial $O_{h_1}$ signal.

For the joint analysis of the conformal families, we isolate the source-odd response
\begin{equation}
    D=\frac{\delta G_{-|\lambda|}-\delta G_{+|\lambda|}}{2|\lambda|},
    \label{eq:Dodd}
\end{equation}
combining the responses at the same scaled central time $x=t/\beffE$, with each evaluated on its own energy-based thermal clock. This suppresses the numerical transient and even-order source corrections. On a common pairing-based clock, the leading dimensions extracted from the source-odd and null-subtracted responses agree within $0.01$ at $\beta J=32,48$. We fit the first three conformal families simultaneously across the continuum source sweep, fixing their dimensions and imposing the linear dependence on $\delta$ of Eq.~\eqref{eq:Alin}, with the overall source factor absorbed into the amplitudes of $D$ and a separate stationary contribution $C$ for each $\delta$. We fit the complex response over $t/\beffE\in[0.25,0.8]$, varying the lower bound up to $0.30$, with inverse-magnitude weights computed after subtracting the late-time median ($t/\beffE\geq1$). Within the retained windows, the phases of $p_1/q_1$ and $p_2/q_2$ deviate from the real axis by at most $0.003$ and $0.02$ radians, respectively.

Under variation of the fitting window, the suppression points of $A_1$ lie in the ranges $0.771$--$0.772$ and $1.355$--$1.385$ for $\beta J=48$ and $64$, respectively, while those of $A_2$ lie in the ranges $0.532$--$0.535$ and $0.541$--$0.551$. Near suppression of the leading family, the extracted subleading response is consistent with the conformal profile $F_{h_2}$ and its predicted temperature scaling [Fig.~\ref{fig:engineered}(b)]. With identical data, fitting windows and weights, the two-family fit containing $F_{h_2}$ gives a weighted $\chi^2$ smaller by a factor of $2.4$--$8.3$ than the corresponding fit containing $F_{h_3}$. These results support the presence of an independent $O_{h_2}$ contribution, although its amplitude is less robustly determined than that of $O_{h_1}$.

\section{KKTZ: numerical results}\label{sec:kktzresults}

\begin{figure}
\centering
\includegraphics[width=0.5\linewidth]{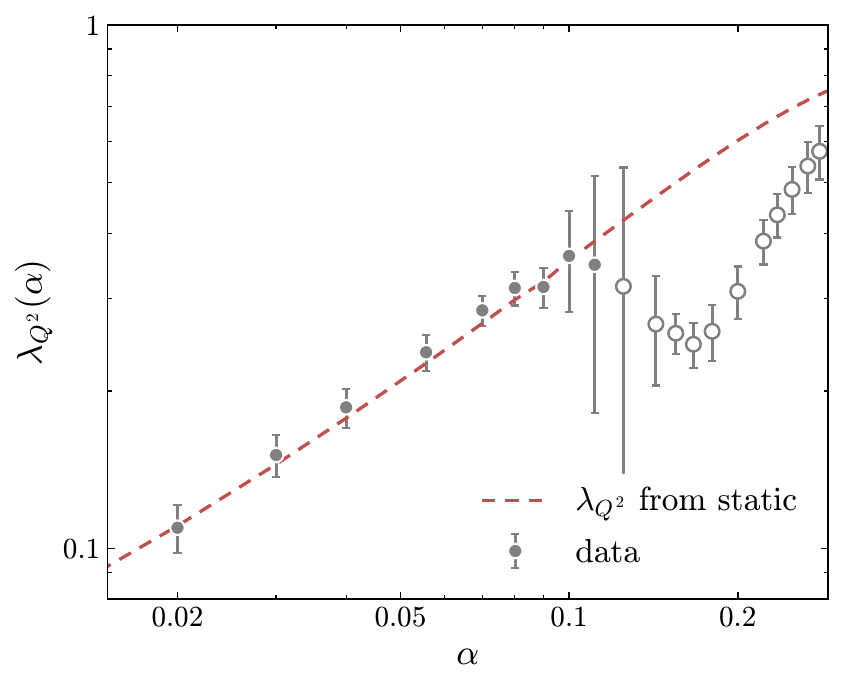}
\caption{Double-trace coupling $\lambda_{Q^2}$ obtained from the quench rate and response amplitude (symbols) and the static susceptibility (dashed). Filled symbols denote $\alpha\leq1/9$.}
\label{fig:lambda}
\end{figure}
\subsection{Infrared relaxation and the $Q^2$ coupling}\label{sec:kktz}\label{sec:kktzfits}

For main-text Fig.~3(b), we fit Eq.~(C4) of the main text with $h_Q$ fixed to the ladder-kernel prediction, using $\beta J=6$--$42$ and withholding $\beta J=48$ to test the extrapolation. The shaded bands combine the fitting uncertainty with variation of the fitted temperature window, but do not include the time-step dependence discussed in Sec.~\ref{sec:convergence}. Allowing both $h_Q$ and $c_{\rm IR}$ to vary, we use $\beta J=12$--$48$ for the extraction in the inset. For $1/50\leq\alpha\leq1/8$, the inferred dimension agrees with the conformal value to within $1.3\%$, with agreement within the combined uncertainties extending to $\alpha\simeq1/7$. To extract the double-trace coupling, we fit both $A_Q$ and $h$ over $t/\beta\in[1,2]$. The fitted exponent agrees with the independently extracted $h_{\rm eff}$. We fit the rate correction to $h_Q-h_{\rm eff}=c_{\rm IR}(\beta J)^{-\omega_\alpha}-c_2(\beta J)^{-2\omega_\alpha}$ and extrapolate the rescaled amplitude using $A_Q(\beta J)(\beta J)^{\omega_\alpha}=A_{Q,0}+d_1(\beta J)^{-\omega_\alpha}+d_2(\beta J)^{-2\omega_\alpha}$. Both fits are unweighted and use $\beta J=12$--$48$. The static response is fitted to the quadratic expansion in Eq.~\eqref{eq:kktzstaticexpansion} over the same temperature range, at $\mu/J=1.25\times10^{-3}$. Figure~\ref{fig:lambda} compares the static and dynamical determinations of $\lambda_{Q^2}$. Within the quadratic double-trace approximation, they agree within the reported uncertainties for $\alpha\leq1/9$, with central values differing by at most $6\%$ for $\alpha\leq1/10$. This agreement is a nontrivial check: the rate probes the position of a dynamical pole, whereas the static response probes the same interaction through a zero-frequency susceptibility. The infrared fits become less well conditioned as $\alpha\to0^+$, where $(\beta J)^{-\omega_\alpha}$ varies slowly with temperature, and cease to be reliable near $\alpha=1/3$, where UV-controlled relaxation becomes dominant.

Replacing the quadratic term in $(\beta J)^{-\omega_\alpha}$ with a $(\beta J)^{-1}$ correction in both the rate and amplitude fits changes the dynamical estimate of $\lambda_{Q^2}$ by less than $10\%$ for $\alpha\leq0.08$ and approximately $27\%$ at $\alpha=1/9$. The static extraction relies explicitly on the coefficient of $(\beta J)^{-2\omega_\alpha}$, while the available temperature range does not resolve the two subleading corrections independently. These systematic uncertainties are not included in Fig.~\ref{fig:lambda}.

\subsection{UV-controlled relaxation}\label{sec:kktzuvresults}

For main-text Fig.~3(b), we fit the UV-controlled relaxation using $h_{\rm eff}=\Gamma_{\rm UV}\beta J/(2\pi)$, neglecting the residual temperature dependence. As for the infrared fit, we use $\beta J=6$--$42$, withholding $\beta J=48$ to test the extrapolation.

\begin{figure}
\centering
\includegraphics[width=\textwidth]{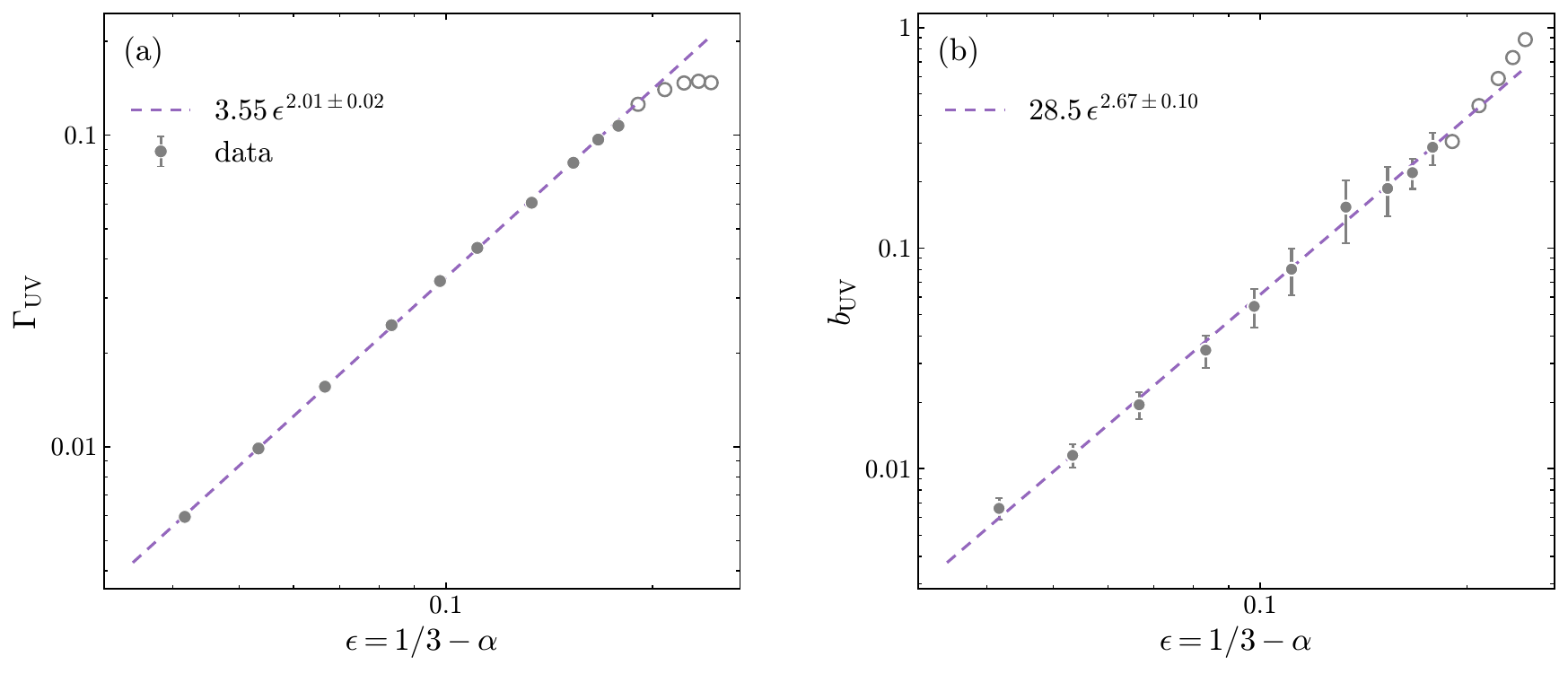}
\caption{UV-controlled relaxation of the nearly conserved KKTZ charge. (a) Temperature-independent rate coefficient $\Gamma_{\rm UV}$ and (b) finite-temperature coefficient $b_{\rm UV}$, extracted from Eq.~\eqref{eq:kktzuvfit}, against $\epsilon=1/3-\alpha$. Dashed lines are power-law fits for $\alpha\geq1/5$. Open symbols have only two UV data points and no estimated fit uncertainty; other error bars combine fitting and temperature-window uncertainties.}
\label{fig:gammauv}
\end{figure}

To examine the residual temperature dependence, we also perform two-parameter fits to Eq.~\eqref{eq:kktzuvfit}, where the rate is normalized by $J_{\rm eff}$ rather than $J$, varying the fitted temperature interval to assess stability. The resulting coefficients follow the power laws $\Gamma_{\rm UV}=3.55\,\epsilon^{2.01\pm0.02}$ and $b_{\rm UV}=28.5\,\epsilon^{2.67\pm0.10}$, where $\epsilon=1/3-\alpha$ [Fig.~\ref{fig:gammauv}]. The former agrees with the quadratic prediction for weakly broken charge conservation, while the latter characterizes the residual temperature dependence. Both coefficients vanish toward the conserved-charge point.

\begin{thebibliography}{56}
\bibitem{Hsum}
More generally, $H'$ may couple to several primary fields, $H'\sim\sum_\nu c_\nu\Phi_\nu$, whose contributions to the linear response can be treated separately.
\bibitem{KMnote}
This is closely related to a $(0+1)$-dimensional analogue of the Calabrese--Cardy boundary-CFT construction, the Kourkoulou--Maldacena construction, see \cite{SM} for discussion of boundary quenches.
\bibitem{P_t}
For quartic SYK, $\Delta=1/4$, the integral can also be evaluated exactly within conformal linear response, $\langle P(t)\rangle \simeq-\frac{2\mu}{J\sqrt{\pi}} \log\coth\left(\frac{\pi t}{2\beta}\right)$.
\end{thebibliography}
\end{document}